\documentclass[a4paper,11pt]{article}
\usepackage{float}
\usepackage{jcappub} 
\usepackage{tikz}
\usetikzlibrary{arrows.meta,positioning}
\providecommand{\Cfm}{\mathbf C_{\rm fm}}
\providecommand{\Chlp}{\mathbf C_{\rm HLP}}
\providecommand{\Ct}{\mathbf C_{t}}

\title{CMB cosmology with simulation-based inference}

\author[1]{Xing Li\note{Corresponding author.},}
\author{Alan F. Heavens}
\author{and Andrew H. Jaffe}

\affiliation{
Imperial Centre for Inference and Cosmology (ICIC),
Imperial Astrophysics, Department of Physics, Imperial College London,
Blackett Laboratory, Prince Consort Road, London SW7 2AZ, U.K.
}

\emailAdd{xing.li23@imperial.ac.uk}

\abstract{The increasing precision of cosmological observations calls for inference methods that can account for complex signals and observational effects. We develop and validate a simulation-based inference (SBI) pipeline for the high-$\ell$ temperature and polarisation power spectra of Planck Public Release 4 (PR4). Our forward model accounts for foreground residuals and instrumental noise. For direct comparison with the HiLLiPoP analysis, we construct the same spectral observables and learn their likelihood from simulations. We assess the information retained by a locally Fisher-optimal compression across the parameter region of interest and identify losses away from the fiducial point. We recover nearly all of the missing information by adding a few summaries, compressing $29{,}758$ spectral measurements into $32$ numbers, just nine more than the number of inferred parameters. On simulations, the neural likelihood passes marginal and joint coverage tests, and a control trained on an exactly Gaussian likelihood recovers posterior means to within $0.16\sigma$. On the Planck data, the cosmological posterior means in the joint analysis agree to within $0.15\sigma$ with those from a Gaussian likelihood using the forward-model covariance. There are some differences from the published HiLLiPoP results, which arise mainly from a mismatch between the HiLLiPoP covariance and the effective covariance of our neural likelihood. Having been validated in a case where the Gaussian likelihood approximation is expected to be accurate, the pipeline is ready to be used in future cases where the likelihood is not known.}

\begin{document}
\maketitle
\flushbottom


\section{Introduction} \label{sec:intro}

The temperature and polarisation anisotropies of the cosmic microwave background (CMB) provide precise constraints on the standard cosmological model \cite{Planck2018params}. Their angular power spectra are a central observable in cosmological parameter inference. At high multipoles, each spectrum estimate combines many harmonic modes, motivating the use of Gaussian likelihoods, which have been tested extensively on Planck data \cite{Planck2018Likelihoods,Tristram2024}. On large angular scales the situation is different: few modes are available, the sky is cut and the foregrounds are non-Gaussian, so that the form of the likelihood matters and is often approximated or calibrated with simulations \cite{HamimecheLewis2008,Planck2018Likelihoods}. As future CMB analyses incorporate more realistic models of foregrounds and instrumental effects, including correlated pixel noise, the likelihood may have no tractable analytic form or may be too costly to evaluate repeatedly.

Simulation-based inference (SBI) uses simulated observations to infer model parameters without requiring an analytic expression for the likelihood \cite{Cranmer2020}. SBI has been applied to a wide range of problems in cosmology \cite{Alsing2018LFI,Alsing2019,Leclercq2019SELFI,Brehmer2019Lensing,Gilman2020WDM,Jeffrey2022,Gerardi2021Sirens,Zhao2022PS,SurraoHill2024}. It has yielded cosmological constraints from the weak-lensing data of the Kilo-Degree Survey (KiDS) and the Dark Energy Survey (DES) \cite{KiDS-SBI,Jeffrey2024DESY3}, and from galaxy clustering in the CMASS sample of the Baryon Oscillation Spectroscopic Survey (BOSS) \cite{Hahn}. In CMB analyses, SBI has been used to infer the optical depth to reionisation from the large-scale Planck spectra \cite{deBelsunce2021} and to forecast constraints on the tensor-to-scalar ratio from simulated polarisation maps \cite{Duivenvoorden2025}.

Several stages of an SBI analysis can affect the inferred parameters. Data compression, which is essential, can lose information, density estimation from a finite set of simulations can introduce errors, and the forward model may not adequately describe the observed data. For example, in a Planck $TTTEEE$ analysis restricted to $2\leq\ell\leq10$, score compression lowered the maximum-likelihood estimate of the optical depth by about half a standard deviation relative to the uncompressed estimate \cite{deBelsunce2021}. Comparing only the final posteriors with those of a reference analysis cannot isolate these effects, which may partially cancel. It is therefore important to assess each stage separately, particularly when searching for faint signals such as primordial $B$-modes.

The established HiLLiPoP likelihood for the high-$\ell$ Planck spectra provides a benchmark for these tests \cite{Tristram2024}, as we expect the Gaussian likelihood to be a very good approximation for these data. We apply neural likelihood estimation (NLE) to the multi-frequency $TT$, $TE$ and $EE$ spectra of Planck Public Release 4 (PR4). The joint data vector comprises $29\,758$ elements, from which six cosmological and 17 foreground and calibration parameters are inferred. The forward model generates maps for each detector set, with cross-spectra measured using the same estimator as for the Planck data.

To assess the reliability of the SBI analysis, we examine each stage of the inference separately. A Gaussian likelihood with a theoretical mean and a fixed semi-analytic covariance calculated from the forward model serves as our reference. We first use this likelihood to compare the posteriors before and after compressing the spectra of a simulated sky. Keeping the compressed data fixed, we then compare the posteriors obtained with the Gaussian reference and the neural likelihood trained on forward-model simulations. We test the coverage of the NLE posteriors on independent simulated skies. In a separate control experiment, we assess the accuracy of NLE by training a new network ensemble on summaries drawn directly from the Gaussian reference. A comparison of Gaussian likelihoods for the full Planck spectra isolates the effect of using the published HiLLiPoP covariance in place of the forward-model covariance. Posterior predictive checks assess the agreement between the forward model and the observed data, while Bayesian evidence quantifies the relative support for the different likelihoods.

The paper is organised as follows. Section~\ref{sec:sbi} introduces simulation-based inference. Section~\ref{sec:forward} describes the forward model and the data vector, and section~\ref{sec:compression} the compression and its validation. Section~\ref{sec:controlled-inference} trains and tests the neural likelihood on simulated observations. Section~\ref{sec:realplanck} presents the analysis of the Planck PR4 data, and section~\ref{sec:discussion} summarises our findings and discusses their implications.

\section{Simulation-based inference}
\label{sec:sbi}

Simulation-based inference (SBI) uses a forward model to generate simulated data $\mathbf d$ for a given parameter vector $\theta$. Early approaches such as approximate Bayesian computation (ABC) compare simulated and observed data through a measure of their discrepancy \cite{Beaumont2019}. Neural approaches differ in the quantity they learn from simulated parameter--data pairs. Neural posterior estimation (NPE) learns the posterior density \cite{PapamakariosMurray2016}, neural ratio estimation (NRE) the likelihood-to-evidence ratio \cite{Hermans2020,Cole2022}, and neural likelihood estimation (NLE) the conditional density of the data given the parameters \cite{Papamakarios2019,Alsing2019}. For a detailed review of SBI methods, see Cranmer et al.~\cite{Cranmer2020}.

We use NLE because the likelihood function it learns can be compared directly with other approximations. Here we compare it with a Gaussian likelihood for the same observables and use the same prior density $\pi(\theta)$ to compute both posteriors. Once trained, the amortised estimator can be reused for different observations, making it practical to test posterior coverage on many simulated data sets. The learned likelihood can also be combined with a different prior on $\theta$, provided the training simulations adequately cover the region of high posterior probability under the new prior.

As the dimension of $\mathbf d$ increases, it becomes harder to learn its conditional density reliably from a fixed number of simulations. We therefore compress the data to a low-dimensional summary $\mathbf t=\mathbf t(\mathbf d)$ chosen to retain information about $\theta$. While NPE can learn a compression jointly with the posterior estimator, the NLE approach requires the summary to be defined before learning its conditional density. We describe the construction and validation of this compression in section~\ref{sec:compression}. For fixed $\theta$, the simulator produces samples of $\mathbf t$ from $p_{\rm sim}(\mathbf t\mid\theta)$ but does not provide an explicit expression for this density. So we approximate it with a conditional neural density estimator (NDE),
\begin{equation}
 \widehat L_\phi(\mathbf t\mid\theta) \simeq p_{\rm sim}(\mathbf t\mid\theta),
 \label{eq:nle} 
\end{equation} 
where $\phi$ denotes the network weights. Inference with this surrogate likelihood uses only the information retained by $\mathbf t$.

The training pairs $(\theta_i,\mathbf t_i)$ are obtained by drawing $\theta_i$ from a prior and applying the summary to a simulation at that parameter value. Each pair is thus a draw from $\pi(\theta)\,p_{\rm sim}(\mathbf t\mid\theta)$. At any given $\theta$, the network specifies a normalised density over possible summaries. A single set of weights describes how the mean, scatter and correlations of the summaries vary with $\theta$. We train the network by minimising the mean negative log density assigned to the $N$ training pairs \cite{Alsing2019},
\begin{equation}
 \widehat\phi = \arg\min_\phi\left[-\frac{1}{N}\sum_{i=1}^{N}\log\widehat L_\phi(\mathbf t_i\mid\theta_i)\right].
 \label{eq:nle-objective}
\end{equation}
In expectation over the training pairs, minimising this loss is equivalent to minimising the Kullback--Leibler (KL) divergence from $p_{\rm sim}(\mathbf t\mid\theta)$ to $\widehat L_\phi(\mathbf t\mid\theta)$, averaged over the prior. To keep this divergence small while allowing efficient likelihood evaluation, we use a conditional masked autoregressive flow (MAF) \cite{Papamakarios2017} for the surrogate likelihood.

For observed data $\mathbf d_{\rm obs}$, the trained flow is evaluated at the fixed summary $\mathbf t_{\rm obs}=\mathbf t(\mathbf d_{\rm obs})$ as $\theta$ varies. Multiplying this learned likelihood by the prior gives the approximate posterior up to normalisation,
$
 q_{\widehat\phi}(\theta\mid \mathbf t_{\rm obs})
 \propto \widehat L_{\widehat\phi}(\mathbf t_{\rm obs}\mid\theta)\,\pi(\theta) $, and we sample this posterior using Markov chain Monte Carlo (MCMC) to obtain parameter estimates and credible intervals.

\section{Planck PR4-compatible forward model}
\label{sec:forward}

We base our analysis on Planck Public Release 4 (PR4), the latest Planck data release. The PR4 frequency and detector-set maps are produced by the NPIPE processing pipeline, which jointly processes LFI and HFI data and improves the treatment of instrumental noise and systematic effects \cite{NPIPE2020}.

We simulate the high-$\ell$ $TT$, $TE$ and $EE$ spectral data vector of the PR4 HiLLiPoP analysis \cite{Tristram2024}. HiLLiPoP uses a pseudo-$C_\ell$ approach to estimate angular cross-spectra and provides a conventional likelihood incorporating an explicit spectral foreground model. Our forward model assumes that, after masking and pre-processing, the residual foregrounds on the retained sky are adequately described by statistically isotropic Gaussian fields. We follow the corresponding data construction to generate a HiLLiPoP-compatible spectral vector for SBI. The conventional and simulation-based analyses thus start from the same spectral data vector. Because the present analysis is restricted to high-$\ell$, the optical depth, typically constrained by low-$\ell$ information, is informed with a Gaussian prior.

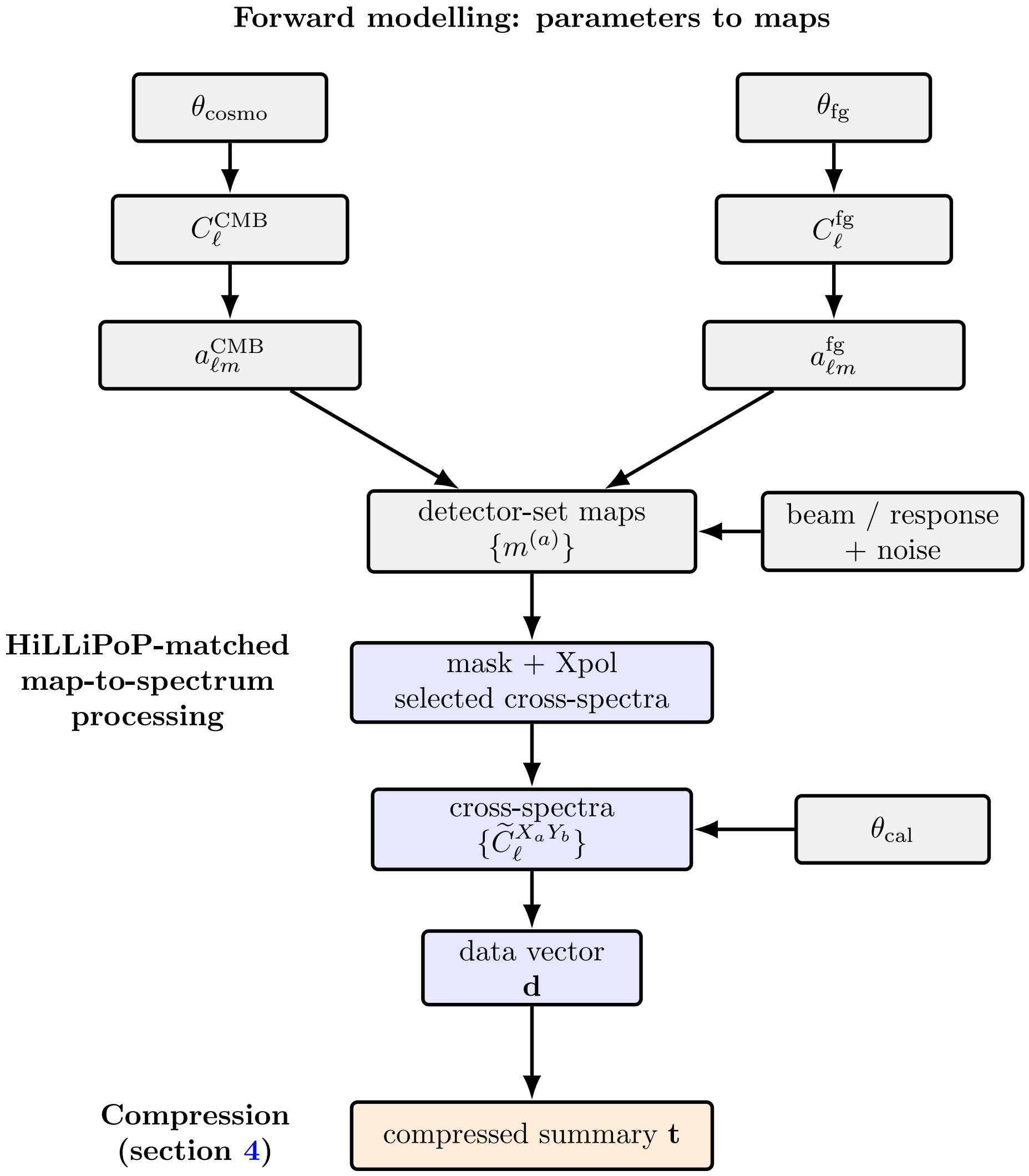
\begin{figure}[t]
\centering

\begin{tikzpicture}[
  >=Latex,
  every node/.style={font=\small},
  box/.style={
    draw,
    rounded corners=2pt,
    very thick,
    align=center,
    minimum height=8mm,
    inner sep=3pt
  },
  forward/.style={box, fill=gray!12},
  spectral/.style={box, fill=blue!10},
  compress/.style={box, fill=orange!15},
  note/.style={font=\scriptsize, text=black!65, align=center},
  grouplabel/.style={font=\small\bfseries, align=center}
]

\node[grouplabel] at (0,1.05) {Forward modelling: parameters to maps};

\node[forward, minimum width=23mm] (tc) at (-3.6,0) {$\theta_{\rm cosmo}$};
\node[forward, minimum width=28mm] (cc) at (-3.6,-1.45) {$C_\ell^{\rm CMB}$};
\node[forward, minimum width=31mm] (ac) at (-3.6,-2.95) {$a_{\ell m}^{\rm CMB}$};

\node[forward, minimum width=23mm] (tf) at (3.6,0) {$\theta_{\rm fg}$};
\node[forward, minimum width=28mm] (cf) at (3.6,-1.45) {$C_\ell^{\rm fg}$};
\node[forward, minimum width=31mm] (af) at (3.6,-2.95) {$a_{\ell m}^{\rm fg}$};

\node[forward, minimum width=39mm] (maps) at (0,-5.05)
  {detector-set maps\\$\{m^{(a)}\}$};

\node[forward, minimum width=31mm] (resp) at (4.3,-5.05)
  {beam / response\\+ noise};

\node[spectral, minimum width=43mm] (pipe) at (0,-6.85)
  {mask + Xpol\\selected cross-spectra};

\node[grouplabel, anchor=east] (pipelineTitle) at (-2.75,-6.85)
  {HiLLiPoP-matched\\map-to-spectrum\\processing};

\node[spectral, minimum width=38mm] (spec) at (0,-8.60)
  {cross-spectra\\$\{\widetilde C_\ell^{X_aY_b}\}$};

\node[forward, minimum width=23mm] (tcal) at (4.3,-8.60) {$\theta_{\rm cal}$};

\node[spectral, minimum width=26mm] (d) at (0,-10.25)
  {data vector\\$\mathbf d$};

\node[compress, minimum width=43mm] (t) at (0,-12.25)
  {compressed summary $\mathbf t$};

\node[grouplabel, anchor=east] (compressTitle) at (-2.75,-12.25)
  {Compression\\(section~\ref{sec:compression})};

\draw[->, very thick] (tc) -- (cc);
\draw[->, very thick] (cc) -- (ac);
\draw[->, very thick] (tf) -- (cf);
\draw[->, very thick] (cf) -- (af);

\draw[->, very thick] (ac) -- (maps);
\draw[->, very thick] (af) -- (maps);
\draw[->, very thick] (resp) -- (maps);

\draw[->, very thick] (maps) -- (pipe);
\draw[->, very thick] (tcal) -- (spec);
\draw[->, very thick] (pipe) -- (spec);
\draw[->, very thick] (spec) -- (d);
\draw[->, very thick] (d) -- (t);

\end{tikzpicture}

\caption{Generative construction of the PR4-compatible forward model and the high-$\ell$ spectral data vector. The upper part generates the detector-set maps from the cosmological and foreground parameters. The lower part follows the HiLLiPoP map-to-spectrum processing, in which the calibration parameters $\theta_{\rm cal}$ are applied to the cross-spectra $\widetilde C_\ell^{X_aY_b}$ estimated using a pseudo-$C_\ell$ method, and produces the data vector $\mathbf d$. Here $a$ and $b$ label detector sets and $X,Y\in\{T,E\}$. The data vector is then compressed to the summary $\mathbf t$ of a few tens of numbers (section~\ref{sec:compression}), on which the neural likelihood is trained.}
\label{fig:pipeline}

\end{figure}

As shown in figure~\ref{fig:pipeline}, the forward model generates maps, but the data vector $\mathbf d$ contains only two-point statistics of these maps, namely the high-$\ell$ $TT$, $TE$ and $EE$ cross-spectra. Stochastic sky realisations, anisotropic detector noise, masking and detector-set structure all enter before or during spectrum estimation. Generating maps therefore allows these effects to propagate into the measured spectra through the same analysis chain, rather than introducing them only at the level of the final spectra. It also leaves a natural route for adding more realistic instrumental or processing effects.

\subsection{Forward model}
\label{sec:forward-model}

For each parameter choice, the map-level forward model generates $T/Q/U$ maps for the six detector sets 100A, 100B, 143A, 143B, 217A and 217B (frequencies in GHz). The parameter vector is divided into cosmological, foreground and calibration blocks, $\theta=(\theta_{\rm cosmo},\theta_{\rm fg},\theta_{\rm cal})$. The first two determine the statistical properties of the simulated sky; calibration acts at spectrum level and is described in section~\ref{sec:datavector}. We generate the maps at $N_{\rm side}=2048$ using multipoles up to $\ell_{\max}=2800$.

The six cosmological parameters $\theta_{\rm cosmo}=(\omega_{\rm b},\omega_{\rm c},\theta_{\rm MC},n_{\rm s},\ln(10^{10}A_{\rm s}),\tau)$ are the physical baryon and cold dark matter densities, the acoustic scale parameter, the scalar spectral index, the logarithmic scalar amplitude and the optical depth to reionisation, respectively. For a given $\theta_{\rm cosmo}$, CAMB computes the lensed $TT$, $TE$, $EE$ and $BB$ spectra \cite{Lewis2000CAMB}. We represent the CMB sky by a zero-mean vector $\mathbf s_{\ell m}=(a_{\ell m}^{T},a_{\ell m}^{E},a_{\ell m}^{B})^{\mathsf T}$ with covariance $\langle\mathbf s_{\ell m}\mathbf s_{\ell' m'}^\dagger\rangle=\mathbf C_\ell^{\rm CMB}(\theta_{\rm cosmo})\,\delta_{\ell\ell'}\delta_{mm'}$.

Assuming parity symmetry, the $TB$ and $EB$ spectra vanish, so that
\begin{equation}
\mathbf C_{\ell}^{\rm CMB}
=
\begin{pmatrix}
C_\ell^{TT} & C_\ell^{TE} & 0\\
C_\ell^{TE} & C_\ell^{EE} & 0\\
0 & 0 & C_\ell^{BB}
\end{pmatrix}.
\label{eq:forward-cmb-matrix}
\end{equation}
We draw one Gaussian CMB realisation using the lensed spectra as its covariance.\footnote{We do not explicitly remap the CMB, so our realisations omit the non-Gaussian correlations induced by lensing. At Planck sensitivity, their contribution to the covariance of the $TT$, $TE$ and $EE$ spectra is expected to have little effect on cosmological parameter uncertainties \cite{BenoitLevy2012}.} The same realisation is shared by all six detector sets. The sampled CMB $B$ field enters the $Q/U$ maps, but the spectra used for inference are restricted to $TT$, $TE$ and $EE$.

The foreground block contains the Galactic dust amplitudes and spectral indices in temperature and polarisation, $A_{\rm dust}^{T}$, $\beta_{\rm dust}^{T}$, $A_{\rm dust}^{P}$ and $\beta_{\rm dust}^{P}$. It also includes the cosmic infrared background (CIB) parameters $A_{\rm CIB}$ and $\beta_{\rm CIB}$, the thermal and kinetic Sunyaev--Zeldovich (tSZ and kSZ) amplitudes $A_{\rm tSZ}$ and $A_{\rm kSZ}$, the tSZ--CIB correlation $\xi$ and the radio and infrared (IR) point-source amplitudes $A_{\rm radio}$ and $A_{\rm IR}$. Their multifrequency power spectra follow the PR4 HiLLiPoP v4.2 prescription \cite{Tristram2024}. Galactic dust contributes $TT$, $EE$ and ordered $TE/ET$ spectra. The remaining components contribute temperature spectra only, including the prescribed tSZ--CIB cross-correlation. The foreground spectral templates, their frequency scalings and normalisation conventions are described in appendix~\ref{app:numerics}. We do not include synchrotron, free--free or polarised point-source emission.

HiLLiPoP specifies the power spectra of the foregrounds rather than their sky realisations. To generate maps, we must choose a field with those spectra. We adopt a statistically isotropic Gaussian field.  It reproduces the foreground two-point statistics by construction but does not contain anisotropy and non-Gaussianity of the real foregrounds. If $\mathbf f_{\ell m}$ collects the foreground modes across frequencies and components, we take $\langle\mathbf f_{\ell m}\rangle=0$ and $\langle\mathbf f_{\ell m}\mathbf f_{\ell' m'}^\dagger\rangle=\mathbf F_\ell(\theta_{\rm fg})\,\delta_{\ell\ell'}\delta_{mm'}$.

For Galactic dust, the multifrequency covariance has the block form
\begin{equation}
\mathbf F_\ell^{\rm dust}
=
\begin{pmatrix}
\mathbf F_\ell^{TT} & \mathbf F_\ell^{TE}\\
\mathbf F_\ell^{ET} & \mathbf F_\ell^{EE}
\end{pmatrix}.
\label{eq:forward-dust-cov}
\end{equation}
The corresponding field vector contains the $T$ and $E$ modes at 100, 143 and 217\,GHz, so each block of $\mathbf F_\ell^{\rm dust}$ is $3\times3$. For unequal frequencies, $TE$ and $ET$ are kept separate because the temperature and polarisation frequency scalings differ. The CIB and tSZ fields are sampled jointly to preserve their prescribed cross-correlation; the kSZ, radio and dusty/IR components are temperature-only Gaussian fields with deterministic frequency scaling. The A/B splits at a given nominal frequency share one foreground realisation, with cross-frequency correlations inherited from $\mathbf F_\ell$. We regularise the dust covariance before sampling to ensure that it is positive semidefinite, with only a small effect on the mean of the compressed summaries (appendix~\ref{app:numerics}).

Each detector set observes the common CMB sky and the foreground realisation at its frequency. Before map synthesis, the $T$, $E$ and $B$ harmonic coefficients are filtered by the detector-set beam. Writing $\nu_a\in\{100,143,217\}\,{\rm GHz}$ for detector set $a$, the signal map is
\begin{equation}
\mathbf m_{\rm sig}^{(a)}
=
\mathcal Y_{N_{\rm side}}
\left[
\mathbf B_\ell^{(a)}
\left(
\mathbf s_{\ell m}
+
\mathbf f_{\ell m}^{(\nu_a)}
\right)
\right].
\label{eq:forward-signal-map}
\end{equation}
Here $\mathbf B_\ell^{(a)}=\operatorname{diag}(B_{\ell,T}^{(a)},B_{\ell,E}^{(a)},B_{\ell,B}^{(a)})$ denotes the beam applied to detector set $a$. The operator $\mathcal Y_{N_{\rm side}}$ denotes the inverse polarised spherical-harmonic transform from $T/E/B$ coefficients to a $T/Q/U$ map. The $N_{\rm side}=2048$ HEALPix pixel window is applied separately during map synthesis. 

We draw noise in map space using the NPIPE detector-set per-pixel white-noise covariance products. The six $II$, $IQ$, $IU$, $QQ$, $QU$ and $UU$ fields define a spatially varying local $3\times3$ covariance for $(T,Q,U)$. For detector set $a$ and pixel $p$, the noise vector $\mathbf n_{a,p}=(n^T_{a,p},n^Q_{a,p},n^U_{a,p})^{\mathsf T}$ has zero mean and covariance
\begin{equation}
\boldsymbol\Sigma_{a,p}
=
\begin{pmatrix}
\Sigma^{TT}_{a,p} & \Sigma^{TQ}_{a,p} & \Sigma^{TU}_{a,p}\\
\Sigma^{TQ}_{a,p} & \Sigma^{QQ}_{a,p} & \Sigma^{QU}_{a,p}\\
\Sigma^{TU}_{a,p} & \Sigma^{QU}_{a,p} & \Sigma^{UU}_{a,p}
\end{pmatrix}.
\end{equation}
The ensemble covariance of the noise is then $\langle\mathbf n_{a,p}\mathbf n_{b,p'}^{\mathsf T}\rangle=\boldsymbol\Sigma_{a,p}\,\delta_{ab}\delta_{pp'}$. We generate a noise realisation by drawing, in each pixel, a Gaussian vector with covariance $\boldsymbol\Sigma_{a,p}$. The noise is therefore spatially inhomogeneous and correlated between the Stokes parameters of a pixel, but uncorrelated between pixels and between detector sets. It contains no large-scale correlated component from the time-ordered data. A small numerical correction is applied where a local covariance matrix is not positive semidefinite and therefore cannot be factorised directly. Implementation details are given in appendix~\ref{app:numerics}.

The final map for detector set $a$ is therefore $\mathbf m^{(a)}=\mathbf m_{\rm sig}^{(a)}+\mathbf n^{(a)}$. Each simulation contains one common CMB sky, correlated foreground realisations, and detector-set-specific response and noise.

\subsection{From maps to the HiLLiPoP spectral data vector}
\label{sec:datavector}

The map simulator described in section~\ref{sec:forward-model} produces one $T/Q/U$ map for each of the six detector sets. The subsequent reduction follows the procedure used to construct the PR4 HiLLiPoP data vector \cite{Tristram2024}, so that each simulated sky is described by the same spectral observables as the Planck data.

At each frequency, the two detector-set maps share the same apodised sky mask. The effective sky fractions are 75\%, 66\% and 52\% at 100, 143 and 217\,GHz, respectively \cite{Tristram2024}. The temperature monopole and dipole are removed over the retained sky before the harmonic transform. Xpol, the polarised extension of Xspect \cite{Tristram2005Xspect}, uses a pseudo-$C_\ell$ method to estimate the cross-spectra for the 15 distinct pairs of detector sets. It corrects for mode coupling induced by the masks and deconvolves the beam and HEALPix pixel window functions. The resulting spectra are denoted by $\widetilde C_\ell^{X_aY_b}$, where $a$ and $b$ label detector sets and $X,Y\in\{T,E\}$. Because the noise realisations are independent between detector sets in the simulations, the noise cross-spectrum vanishes in expectation for each pair.

In the simulations, calibration factors rescale the detector-set cross-spectra before they are combined by frequency. The relative calibration $c_a$ of each detector set is defined with respect to 143A, for which $c_{143{\rm A}}=1$. Absolute calibration $A_{\rm Planck}$ is common for all six detector sets. HiLLiPoP fixes the polarisation efficiency $\eta_a$ to unity at 100 and 143\,GHz and to 0.975 at 217\,GHz \cite{Tristram2024}.

The temperature and polarisation gains and the calibrated cross-spectrum are then
\begin{align}
  g_a^T &= \frac{c_a}{A_{\rm Planck}},
  \label{eq:gain-T}\\
  g_a^E &= \frac{c_a\,\eta_a}{A_{\rm Planck}},
  \label{eq:gain-E}\\
  \widetilde C_{\ell,\rm cal}^{X_aY_b}
    &= g_a^X g_b^Y\,\widetilde C_\ell^{X_aY_b}.
  \label{eq:spectrum-calibration}
\end{align}
The response to a change in calibration, therefore, depends on the underlying CMB and foreground spectra. 

The 15 detector-set pairs form six frequency pairs across the 100, 143 and 217\,GHz channels. Within each frequency there is one $A\times B$ pair, while two different frequencies contribute four detector-set pairs. For a frequency pair $i\times j$ and a spectrum type $S\in\{TT,TE,EE\}$, let $\mathcal P_{ij}^{S}$ denote the set of detector-set spectra entering the average. For $TE$, the two spectra $T_aE_b$ and $E_aT_b$ are estimated separately and enter with their respective weights. With the fixed HiLLiPoP inverse-variance weight $w_\ell^\alpha$ for each contributing spectrum $\alpha$, the frequency spectrum is
\begin{equation}
  \widetilde C_{\ell,ij}^{S}
  =
  \frac{\displaystyle\sum_{\alpha\in\mathcal P_{ij}^{S}}
    w_\ell^\alpha\,\widetilde C_{\ell,\rm cal}^{\alpha}}
       {\displaystyle\sum_{\alpha\in\mathcal P_{ij}^{S}}
    w_\ell^\alpha}.
  \label{eq:frequency-coaddition}
\end{equation}

Each frequency spectrum is converted to $D_\ell=\ell(\ell+1)C_\ell/(2\pi)$ and restricted to the multipole range adopted by HiLLiPoP for that frequency pair and spectrum type \cite{Tristram2024}. The resulting $TT$, $TE$ and $EE$ blocks contain $10\,646$, $9\,816$ and $9\,296$ elements, respectively. Stacking the three blocks gives the joint data vector $\mathbf d_{TTTEEE}=(\mathbf d_{TT}^{\mathsf T},\mathbf d_{TE}^{\mathsf T},\mathbf d_{EE}^{\mathsf T})^{\mathsf T}$ with $29\,758$ elements. The three individual blocks and the joint vector define the four data combinations used throughout. For each combination, the SBI and Gaussian analyses start from the same spectral data vector.

\subsection{Forward-model approximations and the Gaussian reference}
\label{sec:simulator-validation}

The map model makes three approximations that affect the statistics of the simulated cross-spectra.
\begin{itemize}
\item \emph{CMB.} Drawing Gaussian CMB maps from the lensed CAMB spectra retains the lensing-induced smoothing of the $TT$, $TE$ and $EE$ spectra. This approximation omits the connected four-point contribution of lensing to their covariance \cite{BenoitLevy2012}.
\item \emph{Foregrounds.} The simulated foregrounds are statistically isotropic Gaussian fields with prescribed power spectra. Real Galactic dust is anisotropic \cite{Planck2018Dust}, unresolved point sources give rise to non-Gaussian shot noise \cite{Lacasa2012}, and the thermal Sunyaev--Zeldovich signal is intrinsically non-Gaussian \cite{Planck2015tSZ}. These features can affect the scatter of the observed spectra.
\item \emph{Instrument.} The noise variance varies across the sky. Noise draws are independent between pixels and between detector sets, and the beams are symmetric. The model omits correlated time-stream noise, temperature-to-polarisation leakage and map-making effects \cite{NPIPE2020}.
\end{itemize}

Cross-spectrum estimates are quadratic in the maps. On the masked sky, each estimate combines products of coupled harmonic modes. At high multipoles many modes contribute, motivating a Gaussian approximation to the sampling distribution $p_{\rm sim}(\mathbf d\mid\theta)$ of the simulated spectra \cite{Tristram2024}. The HiLLiPoP likelihood is defined as
\begin{equation}
 L_\mathrm{HLP}(\mathbf d\mid\theta)
 =\mathcal N\!\left[\mathbf d;\,\boldsymbol\mu(\theta),\,\Chlp\right].
 \label{eq:hillipop-likelihood}
\end{equation}
Its mean $\boldsymbol\mu(\theta)$ is computed from the CMB spectra predicted by CAMB and the original HiLLiPoP foreground templates, with calibration, frequency coaddition, and multipole selection as described in section~\ref{sec:datavector}.

The covariance $\Chlp$ is computed with the semi-analytic Xpol prescription used by HiLLiPoP \cite{Tristram2005Xspect,Tristram2024}. For statistically isotropic Gaussian fields on the full sky, Wick's theorem gives the covariance of two cross-spectra,
\begin{equation}
 \operatorname{Cov}\!\left(
   \widetilde C_\ell^{X_aY_b},\widetilde C_{\ell'}^{W_cZ_d}\right)
 =\frac{\delta_{\ell\ell'}}{2\ell+1}
  \left[C_\ell^{X_aW_c}C_\ell^{Y_bZ_d}
       +C_\ell^{X_aZ_d}C_\ell^{Y_bW_c}\right],
 \label{eq:fullsky-covariance}
\end{equation}
where the spectra on the right include noise power when the two field indices refer to the same detector set. Independent detector-set noise thus contributes to the variance of a cross-spectrum even though its mean contribution vanishes. On the masked sky, Xpol combines the input spectra with the mask coupling kernels and the mode-decoupling matrices of the estimator. This approximation represents the spatially varying noise through its mean spectrum. The HiLLiPoP covariance $\Chlp$ uses  auto- and cross-spectra measured directly from the Planck PR4 detector-set maps, smoothed with a Gaussian kernel of width $\sigma_\ell=5$ \cite{Tristram2024}. The covariance of the 15 detector-set cross-pairs is propagated through frequency coaddition and multipole selection to give a $29\,758\times29\,758$ joint covariance matrix. Its diagonal blocks give the covariances for $TT$, $TE$ and $EE$.

We also define a fiducial \emph{Gaussian reference likelihood} as
\begin{equation}
 L_G(\mathbf d\mid\theta)
 =\mathcal N\!\left[\mathbf d;\,\boldsymbol\mu(\theta),\,\Cfm\right].
 \label{eq:gaussian-reference}
\end{equation}
For $\Cfm$, the inputs are the expected CMB and regularised foreground spectra at the fiducial point $\theta_*$ (table~\ref{tab:neural-parameters}) and the mean noise spectra from 1\,000 noise-only simulations. We expect that this covariance will reflect the actual shape of the full likelihood around the fiducial peak. (The resulting $\Cfm$ is held fixed during inference.)

\section{Information-preserving compression}
\label{sec:compression}

\subsection{MOPED score compression}
\label{sec:score}
The spectral data vectors of section~\ref{sec:datavector} contain between $9\,296$ and $29\,758$ elements. Learning a conditional density of this dimension from $10^5$ simulations is impractical \cite{Cranmer2020,Alsing2018LFI}, so each data vector is compressed to a few tens of numbers before neural likelihood estimation.

Different compressions retain different properties of the data \cite{Pyne2026}. Principal component analysis, for example, selects the directions of largest variance, which need not be those most sensitive to the parameters. We use MOPED score compression \cite{Heavens2000} as our baseline, with the weights computed at a single fiducial point $\theta_*$. For a regular likelihood with $N_\theta$ parameters, the score retains the Fisher information at that point in $N_\theta$ components \cite{AlsingWandelt2018}.

For a differentiable working likelihood, score compression uses the gradient of the log likelihood at a reference point $\theta_*$,
\begin{equation}
    \mathbf t_{\rm score}(\mathbf d)
    =
    \left.
    \nabla_\theta \log p(\mathbf d\mid\theta)
    \right|_{\theta_*}.
    \label{eq:score-compression}
\end{equation}
Each component measures the local change in the log likelihood when the corresponding parameter is varied from $\theta_*$. For the Gaussian reference, whose covariance is fixed, the score is linear in the data. With
\begin{align}
    \boldsymbol\mu_*&=\boldsymbol\mu(\theta_*),
    \label{eq:moped-baseline}\\
    \mathbf J_*&=
    \left.
    \frac{\partial\boldsymbol\mu}{\partial\theta^{\mathsf T}}
    \right|_{\theta_*},
\end{align}
the score and its Fisher matrix are
\begin{align}
    \mathbf t_{\rm score}(\mathbf d)
    &=
    \mathbf J_*^{\mathsf T}\Cfm^{-1}
    (\mathbf d-\boldsymbol\mu_*),
    \label{eq:moped-fisher}\\
    \mathbf F_*
    &=
    \mathbf J_*^{\mathsf T}\Cfm^{-1}\mathbf J_* .
\end{align}
The inverse covariance weights spectral residuals by their expected scatter, while the columns of $\mathbf J_*$ select the directions in which the model spectra respond to the parameters. For this fixed-covariance Gaussian likelihood, MOPED and the score retain the same independent spectral directions \cite{Heavens2000,AlsingWandelt2018}.

We use an orthonormal basis because the score components are correlated and differ widely in scale. Let $\mathbf W$ whiten the data with respect to $\Cfm$, such that $\mathbf W\Cfm\mathbf W^{\mathsf T}=\mathbf I$, and let $\mathbf L_\theta$ be the diagonal matrix of prior standard deviations, so that the standardised parameters are $\boldsymbol\vartheta=\mathbf L_\theta^{-1}\theta$. The matrix $\mathbf D_*=\mathbf W\mathbf J_*\mathbf L_\theta$ then describes the linear response of the whitened spectra to changes in the parameters expressed in units of their prior standard deviations. We perform a singular value decomposition $\mathbf D_*=\mathbf U\mathbf S\mathbf V^{\mathsf T}$. The left singular vectors corresponding to the non-zero singular values span the fiducial response subspace and form an orthonormal basis $\mathbf U_r$, where $r$ is the rank of $\mathbf D_*$. The \emph{baseline score} $\mathbf t_0(\mathbf d)=\mathbf U_r^{\mathsf T}\mathbf W(\mathbf d-\boldsymbol\mu_*)$ gives the coordinates of the whitened spectral residual projected onto this subspace. It carries the same information as $\mathbf t_{\rm score}$, with uncorrelated components of unit variance under the Gaussian reference. The ranks are 21, 15, 14 and 23 for $TT$, $TE$, $EE$ and $TTTEEE$, respectively. For the joint analysis, $29\,758$ spectral elements become 23 numbers.

For $TE$, the rank is 15 for 16 parameters. Dust enters the $TE$ spectra through the product of its temperature and polarisation amplitudes, $A_{\rm dust}^{T}A_{\rm dust}^{P}$. The rescaling $A_{\rm dust}^{T}\to e^{\epsilon}A_{\rm dust}^{T}$, $A_{\rm dust}^{P}\to e^{-\epsilon}A_{\rm dust}^{P}$ leaves the $TE$ mean unchanged, so the response has one direction fewer than the number of parameters. Both amplitudes remain free parameters, each with its own informative prior which breaks the degeneracy.

Away from $\theta_*$, a spectral response can vary nonlinearly and still lie within the fiducial score subspace. Under the Gaussian reference, the component outside this subspace determines the Fisher information lost for each parameter combination. Since NLE is trained across the prior, we evaluate the size of this loss at points drawn from that prior.

\subsection{Completing the compressed summary}
\label{sec:completion}

Multiplicative calibration can reduce the information retained by the baseline score away from $\theta_*$. By equation~\eqref{eq:spectrum-calibration}, each spectrum is multiplied by the gains of its two detector sets. The response of the data to a gain is therefore proportional to the spectrum itself, which depends on the cosmological and foreground parameters. Conversely, the response to those parameters is scaled by the gains. The mixed second derivatives do not vanish (appendix~\ref{app:numerics}), and part of this mixed response lies outside the subspace spanned by the first derivatives at $\theta_*$. The effect is not small in practice, since the priors on the relative calibrations span $\pm5\%$. We therefore add to the baseline score the data-space directions that it misses.

We first need a measure of what a summary misses. We work in the whitened data coordinates and the standardised parameters $\boldsymbol\vartheta$ of section~\ref{sec:score}. The whitened mean response at a general parameter point is
\begin{equation}
    \mathbf D(\boldsymbol\vartheta)
    =\mathbf W
    \frac{\partial\boldsymbol\mu}
         {\partial\boldsymbol\vartheta^{\mathsf T}}.
    \label{eq:whitened-response}
\end{equation}

A linear summary retains a subspace of the whitened data space. Let the columns of $\mathbf U_k$ be an orthonormal basis of the subspace retained by the baseline score and $k$ added directions, with projector
\begin{align}
    \mathbf P_k &= \mathbf U_k\mathbf U_k^{\mathsf T},
    \label{eq:completion-projector}\\
    \mathbf U_k^{\mathsf T}\mathbf U_k &= \mathbf I.
\end{align}

For $k=0$ this is the baseline score, $\mathbf U_0=\mathbf U_r$. The Fisher matrices of the Gaussian reference before and after compression are
\begin{align}
    \mathbf F_{\rm full}(\boldsymbol\vartheta)
       &=\mathbf D^{\mathsf T}\mathbf D,
       \label{eq:retained-information}\\
    \mathbf F_k(\boldsymbol\vartheta)
       &=\mathbf D^{\mathsf T}\mathbf P_k\mathbf D,
\end{align}
and their difference,
\begin{equation}
    \mathbf F_{\rm full}-\mathbf F_k
      =\mathbf D^{\mathsf T}(\mathbf I-\mathbf P_k)\mathbf D
      \succeq 0,
    \label{eq:discarded-information}
\end{equation}
is the information carried by the part of the response that lies outside the retained subspace. Here $\mathbf A\succeq 0$ means that $\mathbf A$ is positive semidefinite. The difference vanishes at $\boldsymbol\vartheta_*$ and can be non-zero away from it.

The lost information may lie along any combination of cosmological, foreground and calibration parameters. To find the worst-retained combination, we add the identity to both Fisher matrices and solve the generalised eigenvalue problem
\begin{align}
    \boldsymbol\Lambda_{\rm full}
       &=\mathbf F_{\rm full}+\mathbf I,
       \label{eq:retention}\\
    \boldsymbol\Lambda_k
       &=\mathbf F_k+\mathbf I,\\
    \boldsymbol\Lambda_k\mathbf v
       &=\rho\,\boldsymbol\Lambda_{\rm full}\mathbf v.
\end{align}
The matrices $\boldsymbol\Lambda_{\rm full}$ and $\boldsymbol\Lambda_k$ are regularised Fisher precision matrices for the standardised parameters. Adding $\mathbf I$ corresponds to assigning independent Gaussian priors of unit variance in these coordinates, rather than using the actual parameter priors. Their inverses provide local estimates of the parameter covariance, including along directions unconstrained by the spectra. Each eigenvalue $\rho$ is the fraction of this regularised precision retained along its parameter direction. Over all linear combinations of parameters, the largest ratio of compressed to full Fisher errors is $1/\sqrt{\rho_{\min}}$, where $\rho_{\min}$ is the smallest eigenvalue.

\begin{figure}[tbp]
    \centering
    \includegraphics[width=\linewidth]{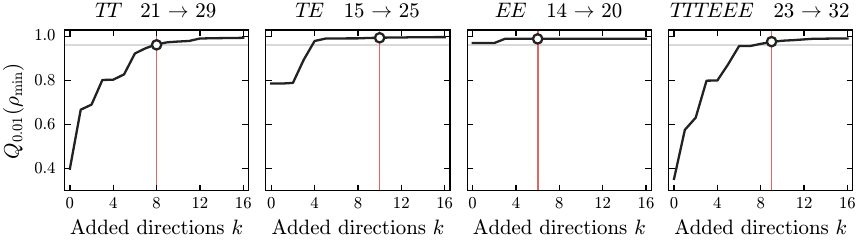}
    \caption{Precision retained by the summary as directions are added to the baseline score. Lines show the first percentile over the validation points of $\rho_{\min}$, the fraction of the precision retained along the worst-retained combination of parameters. The grey horizontal line marks the threshold of $0.961$ in equation~\eqref{eq:retention-threshold}. The red vertical line marks the smallest $k$ that satisfies all three selection criteria in appendix~\ref{app:extra-results}. In $TE$, $EE$ and $TTTEEE$, the precision threshold is met before the mean log determinant on the validation set comes within one standard error of its maximum. The open circle gives the first percentile on the independent test set at the selected $k$.}
    \label{fig:retention}
\end{figure}

Our target is at most a $2\%$ increase in Fisher error for every parameter combination at $99\%$ of the sampled prior points. Writing $Q_{0.01}$ for the first percentile over points drawn from the prior in table~\ref{tab:neural-parameters}, we require
\begin{equation}
    Q_{0.01}\!\left(\rho_{\min}\right)
       \geq(1.02)^{-2}\simeq0.961.
    \label{eq:retention-threshold}
\end{equation}
For the baseline score, this first percentile is about $0.4$ in both $TT$ and $TTTEEE$, corresponding to a worst-case Fisher error ratio of about $1.6$ at the 99th percentile (figure~\ref{fig:retention}).

We add one direction at a time using a prior-averaged form of the D-optimality criterion of experimental design \cite{Kiefer1959}. A candidate unit vector $\mathbf u$ orthogonal to the retained subspace of the whitened data adds $\mathbf D^{\mathsf T}\mathbf u\mathbf u^{\mathsf T}\mathbf D$ to $\boldsymbol\Lambda_k$. We seek the direction giving the largest mean increase in $\tfrac12\ln\det\boldsymbol\Lambda_k$ over $M=256$ construction points $\boldsymbol\vartheta_m$ drawn from the prior,
\begin{equation}
    \Delta(\mathbf u;\mathbf U_k)
      =\frac{1}{2M}\sum_{m=1}^{M}
       \ln\!\left[1+\mathbf u^{\mathsf T}\mathbf D_m
         \boldsymbol\Lambda_{k,m}^{-1}\mathbf D_m^{\mathsf T}\mathbf u\right],
    \label{eq:completion-direction}
\end{equation}
where $\mathbf D_m=\mathbf D(\boldsymbol\vartheta_m)$ and $\boldsymbol\Lambda_{k,m}=\mathbf I+\mathbf D_m^{\mathsf T}\mathbf P_k \mathbf D_m$.

At the construction points we use the first-order expansion of the response about the reference point,
\begin{align}
    \mathbf D_m
      &\simeq \mathbf D_*+
       \sum_j(\vartheta_{m,j}-\vartheta_{*,j})\,\mathbf H_{*,j},
       \label{eq:hessian-response-expansion}\\
    \mathbf H_{*,j}
      &=\left.\frac{\partial\mathbf D}
                        {\partial\vartheta_j}\right|_{\boldsymbol\vartheta_*},
\end{align}
where the Hessians of the whitened mean spectra supply the matrices $\mathbf H_{*,j}$. We measure the retained precision using Jacobians computed directly at the validation and test points.

On a separate validation set, we choose the smallest $k$ that meets the retention threshold and captures nearly all the gain in the mean log determinant (appendix~\ref{app:extra-results}). This gives 8 added directions for $TT$, 10 for $TE$, 6 for $EE$ and 9 for $TTTEEE$. All four completed summaries meet the first-percentile requirement~\eqref{eq:retention-threshold} on the independent test set (figure~\ref{fig:retention} and table~\ref{tab:compression-summary}).

The added directions are appended to the baseline score, which is left unchanged:
\begin{equation}
    \mathbf t(\mathbf d)
       =\begin{pmatrix}\mathbf U_r&\mathbf U_{\rm add}\end{pmatrix}^{\mathsf T}
         \mathbf W(\mathbf d-\boldsymbol\mu_*).
       \label{eq:augmented-summary}
\end{equation}
We call $\mathbf t$ the \emph{completed summary}. It is linear in the data, and its components are uncorrelated with unit variance under the Gaussian reference.

We tested three variants of this construction, which evaluate the responses directly at the construction points, target the worst-retained parameter direction through $\rho_{\min}$ rather than the log-determinant gain, or do both. All four constructions meet the requirement~\eqref{eq:retention-threshold} on independent test points with similar numbers of added directions, and give Gaussian posteriors that agree at the precision tested (appendix~\ref{app:extra-results}).

\subsection{Validation of the compression}
\label{sec:compression-validation}

For each data combination, we take the corresponding spectra of one simulated sky at the fiducial parameters and sample the Gaussian reference posterior three times with the same prior: from the full spectra, from the baseline score and from the completed summary. For a linear summary $\mathbf t=\mathbf B(\mathbf d-\boldsymbol\mu_*)$, the Gaussian reference becomes a Gaussian in $\mathbf t$ with mean $\mathbf B[\boldsymbol\mu(\theta)-\boldsymbol\mu_*]$ and covariance $\mathbf B\Cfm\mathbf B^{\mathsf T}$. Any difference between the three posteriors therefore comes from compression alone.

Table~\ref{tab:compression-results} gives the dimensions. The completion adds between six and ten components. The completed summary is smaller than the full data vector by a factor of several hundred to a thousand.

\begin{table}[tbp]
    \centering
    \small
    \setlength{\tabcolsep}{6pt}
    \renewcommand{\arraystretch}{1.12}
    \begin{tabular}{@{}lrrrr@{}}
        \hline
        Data combination & Full data & Parameters & Baseline score
            & Completed summary\\
        \hline
        $TT$ & $10\,646$ & 21 & 21 & 29\\
        $TE$ & $9\,816$ & 16 & 15 & 25\\
        $EE$ & $9\,296$ & 14 & 14 & 20\\
        $TTTEEE$ & $29\,758$ & 23 & 23 & 32\\
        \hline
    \end{tabular}
    \caption{Dimensions of the full spectral data vectors, the number
    of inferred parameters, and the dimensions of the baseline score and of
    the completed summary used in the rest of the paper.}
    \label{tab:compression-results}
\end{table}

\begin{figure}[tbp]
    \centering
    \includegraphics[width=\linewidth]{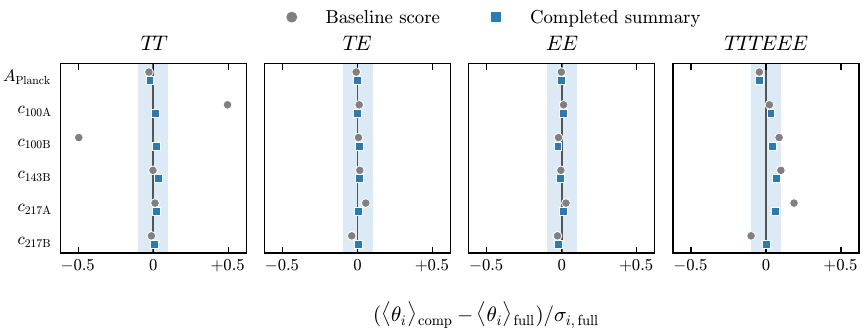}
    \caption{Effect of compression on the posterior means of the
    calibration parameters, for the four data combinations. Points show the
    shift $\Delta_i^{(m)}$ of equation~\eqref{eq:compression-mean-shift}
    for the baseline score (grey circles) and the completed summary (blue
    squares), relative to the Gaussian posterior from the full spectra. The
    band marks $|\Delta_i|\leq0.1$ to guide the eye. Within each panel, all
    posteriors use the same simulated observation, prior and Gaussian
    reference likelihood. Appendix~\ref{app:extra-results} gives complementary comparisons of posterior widths and joint structure.}
    \label{fig:compression-mean-shifts}
\end{figure}

Figure~\ref{fig:compression-mean-shifts} shows the effect on the calibration parameters, where the baseline score is weakest. For each parameter $i$ and summary $m$, we plot
\begin{equation}
    \Delta_i^{(m)}
      =\frac{\langle\theta_i\rangle_m
                  -\langle\theta_i\rangle_{\rm full}}
              {\sigma_{i,\rm full}},
    \label{eq:compression-mean-shift}
\end{equation}
the shift of the posterior mean with respect to the full-spectrum posterior, in units of the full-spectrum standard deviation.

The baseline score shifts calibration parameters by up to $0.50\,\sigma_{\rm full}$ in $TT$ and $0.19\,\sigma_{\rm full}$ in $TTTEEE$. With the completed summary, the largest shift of any parameter is $0.035$, $0.016$, $0.026$ and $0.070\,\sigma_{\rm full}$ for $TT$, $TE$, $EE$ and $TTTEEE$, and no marginal standard deviation changes by more than $1.13\%$. The joint posterior agrees as well. We measure the distance between two posteriors by the symmetrised Kullback--Leibler divergence between Gaussians with their means and covariances (appendix~\ref{app:extra-results}). As a guide to its scale, two Gaussians of equal covariance whose means differ by $\delta$ standard deviations along one direction have a divergence of $\delta^2/2$. In $TT$, the divergence from the full-spectrum posterior falls from $0.28$\,nat for the baseline score to $0.0045$\,nat for the completed summary. These values are equivalent to a single shift of $0.75\sigma$ and $0.09\sigma$ along one parameter combination.

For this simulated sky, the summary recovers the full-spectrum Gaussian posterior with only 20 to 32 components. Together with the retained-precision test across the prior, this shows that, under the Gaussian reference, compression changes the inference very little. We adopt the completed summary for the rest of the paper and denote it $\mathbf t$.

\providecommand{\Cfm}{\mathbf C_{\rm fm}}
\providecommand{\Ct}{\mathbf C_{t}}

\section{Neural likelihood inference on simulated observations}
\label{sec:controlled-inference}

We keep the compressed summary fixed and replace its Gaussian reference likelihood with a neural likelihood trained on forward-model simulations. Simulated skies with known input parameters allow us to assess the resulting posteriors before analysing the Planck data.

The forward model supplies draws from the likelihood, but its density cannot be evaluated directly. Section~\ref{sec:controlled-likelihoods} compares the NLE and Gaussian reference posteriors for one simulated sky. Section~\ref{sec:validation} measures how often the NLE credible regions contain the input parameters over 200 independent skies drawn from the prior predictive distribution. Section~\ref{sec:likelihood-interpretation} measures the network error on a Gaussian likelihood with a known density, then tests how well the two likelihoods describe the scatter of the forward-model simulations.

\subsection{Experimental setup and training}
\label{sec:neural-training}

For each data combination, we train a neural likelihood $\widehat L(\mathbf t\mid\theta)$ for the compressed summary of section~\ref{sec:compression}, which has 29, 25, 20 and 32 components for $TT$, $TE$, $EE$ and $TTTEEE$. The four analyses infer 21, 16, 14 and 23 parameters. Table~\ref{tab:neural-parameters} lists the parameters, their priors and the fiducial values used for the simulated observation of section~\ref{sec:controlled-likelihoods}. All four analyses vary the six cosmological parameters and the calibrations; the foreground parameters depend on the spectra included.

We vary all 23 parameters when generating the training simulations. For each data combination, we condition the neural likelihood only on the parameters inferred in that analysis (table~\ref{tab:neural-parameters}). The remaining parameters vary across the simulations according to their priors. For example, the polarised dust amplitude and spectral index have no effect on the $TT$ likelihood, since the distribution of the temperature maps is independent of both parameters in our model. For $TE$, by contrast, foregrounds that contribute only to temperature leave the mean cross-spectrum unchanged but add temperature power and hence increase the variance of the measured cross-spectrum. This additional scatter is included in the training simulations.

\begin{table}[tbp]
\centering
\begingroup
\footnotesize
\setlength{\tabcolsep}{2.8pt}
\renewcommand{\arraystretch}{1.06}
\begin{tabular}{@{}lp{0.245\linewidth}lp{0.207\linewidth}rl@{}}
\hline
Parameter & Definition & Prior type & Prior & Fiducial & Inferred in\\
\hline
\multicolumn{6}{@{}l}{\rule{0pt}{2.2ex}\emph{Cosmology}}\\
$\omega_{\rm b}$ & Baryon density, $\Omega_{\rm b}h^2$ & Uniform & $[0.0213890,\,0.0228269]$ & $0.0222626$ & All\\
$\omega_{\rm c}$ & Cold dark matter density, $\Omega_{\rm c}h^2$ & Uniform & $[0.1128975,\,0.1271326]$ & $0.118803$ & All\\
$\theta_{\rm MC}$ & Approximate acoustic scale & Uniform & $\begin{gathered}[c][0.010392664,\\0.010423089]\end{gathered}$ & $0.0104087$ & All\\
$\ln(10^{10}A_{\rm s})$ & Log scalar amplitude & Uniform & $[2.995166,\,3.085777]$ & $3.04178456$ & All\\
$n_{\rm s}$ & Scalar spectral index & Uniform & $[0.9512945,\,0.9880370]$ & $0.968198$ & All\\
$\tau$ & Reionisation optical depth & Gaussian & $0.058\pm0.013$ & $0.0580946$ & All\\
\multicolumn{6}{@{}l}{\rule{0pt}{2.2ex}\emph{Foregrounds}}\\
$A_{\rm dust}^{T}$ & Temperature dust rescaling & Gaussian & $1\pm0.1$ & $1.08361$ & TT, TE, J\\
$\beta_{\rm dust}^{T}$ & Temperature dust spectral index & Gaussian & $1.51\pm0.01$ & $1.51307$ & TT, TE, J\\
$A_{\rm dust}^{P}$ & Polarised dust rescaling & Gaussian & $1\pm0.1$ & $1.20007$ & TE, EE, J\\
$\beta_{\rm dust}^{P}$ & Polarised dust spectral index & Gaussian & $1.59\pm0.02$ & $1.59391$ & TE, EE, J\\
$A_{\rm CIB}$ & Clustered CIB amplitude & Uniform & $[0,\,2.669134]$ & $1.0356$ & TT, J\\
$\beta_{\rm CIB}$ & CIB spectral index & Gaussian & $1.75\pm0.06$ & $1.84851$ & TT, J\\
$A_{\rm tSZ}$ & Thermal SZ amplitude & Uniform & $[2.094522,\,11.398840]$ & $5.80804$ & TT, J\\
$A_{\rm kSZ}$ & Kinetic SZ amplitude & Uniform & $[0,\,8.375162]$ & $3.38208$ & TT, J\\
$\xi$ & tSZ--CIB correlation amplitude & Uniform & $[-0.289184,\,1]$ & $0.471335$ & TT, J\\
$A_{\rm radio}$ & Radio Poisson amplitude & Uniform & $[47.091044,\,78.548196]$ & $63.5729$ & TT, J\\
$A_{\rm IR}$ & Infrared Poisson amplitude & Uniform & $[4.809904,\,8.963990]$ & $6.05818$ & TT, J\\
\multicolumn{6}{@{}l}{\rule{0pt}{2.2ex}\emph{Calibration}}\\
$A_{\rm Planck}$ & Overall calibration & Gaussian & $1\pm0.0025$ & $0.9997$ & All\\
$c_{100{\rm A}}$ & Relative gain, 100A & Uniform & $[0.95,\,1.05]$ & $1.003$ & All\\
$c_{100{\rm B}}$ & Relative gain, 100B & Uniform & $[0.95,\,1.05]$ & $1.004$ & All\\
$c_{143{\rm B}}$ & Relative gain, 143B & Uniform & $[0.95,\,1.05]$ & $1.004$ & All\\
$c_{217{\rm A}}$ & Relative gain, 217A & Uniform & $[0.95,\,1.05]$ & $1.001$ & All\\
$c_{217{\rm B}}$ & Relative gain, 217B & Uniform & $[0.95,\,1.05]$ & $1.001$ & All\\
\hline
\end{tabular}
\caption{Parameters and priors for neural likelihood inference. The last column lists the analyses in which each parameter is inferred. All 23 parameters are varied in the training simulations. J denotes the combined $TTTEEE$ analysis; All denotes the four data combinations. Gaussian entries give the mean and standard deviation. Foreground power amplitudes follow the conventions of appendix~\ref{app:numerics} and are specified in $\mu{\rm K}_{\rm CMB}^{2}$ at $\ell=3000$ and 143\,GHz where applicable \cite{Tristram2024}. The fixed calibration factors are given in section~\ref{sec:datavector}. The radio spectral index is fixed at $-0.8$; synchrotron amplitudes are set to zero, and the infrared spectral index follows $\beta_{\rm CIB}$. $H_0$ is derived from $\theta_{\rm MC}$. The fiducial values define the simulated observation of section~\ref{sec:controlled-likelihoods} and the reference point $\theta_*$ of the compression.}
\label{tab:neural-parameters}
\endgroup
\end{table}

The Gaussian priors on the dust parameters, $\beta_{\rm CIB}$ and $A_{\rm Planck}$ follow HiLLiPoP \cite{Tristram2024}. The remaining foreground parameters, the relative calibrations and five cosmological parameters have uniform priors. For this high-$\ell$ analysis we adopt a Gaussian prior on the optical depth, as listed in table~\ref{tab:neural-parameters}.

We generated 100,000 forward-model realisations using Latin hypercube sampling of the parameter priors. A single realisation provides the joint $TTTEEE$ spectral vector, from which the individual data combinations are extracted. We use 90,000 pairs for training and 10,000 for validation, with a common split across the four analyses. Each realisation takes about nine minutes on four CPU cores.

Before training, we change variables in the parameters and in the summaries to improve numerical conditioning. Each parameter is mapped through its prior cumulative distribution $F_j$ to a standard-normal coordinate. Separately, the summaries are centred and whitened with the mean and covariance of the training set,
\begin{align}
u_j
&= \Phi^{-1}\!\left[F_j(\theta_j)\right],
\label{eq:parameter_gaussianization}\\
\widetilde{\mathbf{t}}
&= \mathbf{L}^{-1}
\left(\mathbf{t}-\overline{\mathbf{t}}_{\mathrm{train}}\right).
\label{eq:summary_whitening}
\end{align}
Here $\Phi$ is the standard-normal cumulative distribution and $\mathbf L$ is the Cholesky factor of the training-summary covariance. To express the density of $\widetilde{\mathbf t}$ in the original summary coordinates $\mathbf t$, we multiply it by $|\det\mathbf L|^{-1}$. This factor is constant in $\theta$ and cancels in posterior ratios. We include it when comparing normalised likelihood values in section~\ref{sec:likelihood-interpretation}.

The density estimator is the conditional masked autoregressive flow of section~\ref{sec:sbi}, with eight autoregressive transforms and two masked blocks per transform. We use 128 hidden features for the individual spectra and 192 for $TTTEEE$. Each network is trained with Adam in batches of 1,024, and we retain the weights with the lowest validation loss (appendix~\ref{app:training}).

For each data combination we train ten networks, which differ only in their random initialisation, and combine their densities,
\begin{align}
 \widehat L(\mathbf t\mid\theta)
 &=\sum_{m=1}^{10}w_m\, \widehat L_m(\mathbf t\mid\theta),
 \label{eq:neural-ensemble-density}\\
 w_m
 &=\frac{\exp(-\overline{\ell}_m)}{\sum_{n=1}^{10}\exp(-\overline{\ell}_n)},
 \label{eq:neural-ensemble-weights}
\end{align}
where $\overline{\ell}_m$ is the mean validation negative log-likelihood of member $m$ \cite{Alsing2019,Ho2024LtUILI}. The weights are fixed from the validation simulations before any observation is analysed. They are similar across all four ensembles and range from $0.093$ to $0.103$.

For each observation, we combine the neural likelihood with the priors of table~\ref{tab:neural-parameters}. By default we sample the posterior with four independent chains of the No-U-Turn sampler \cite{HoffmanGelman2014}. We monitor the rank-normalised $\widehat R$ (target $\leq1.01$), effective sample size and chain stability (appendix~\ref{app:training}). We sample the Gaussian reference posteriors with the Metropolis sampler in Cobaya \cite{TorradoLewis2021} until $R-1<0.003$.

\subsection{Posterior for a simulated observation}
\label{sec:controlled-likelihoods}

We first analyse one simulated sky, generated at the fiducial parameters of table~\ref{tab:neural-parameters}. For each data combination we compress its spectra and sample two posteriors with the same prior, one from the neural likelihood and one from the Gaussian reference likelihood of the same summary. If these posteriors agree, this both validates the SBI analysis and indicates that the Gaussian approximation is accurate for these data.

\begin{figure}[tbp]
\centering
\includegraphics[width=\linewidth]{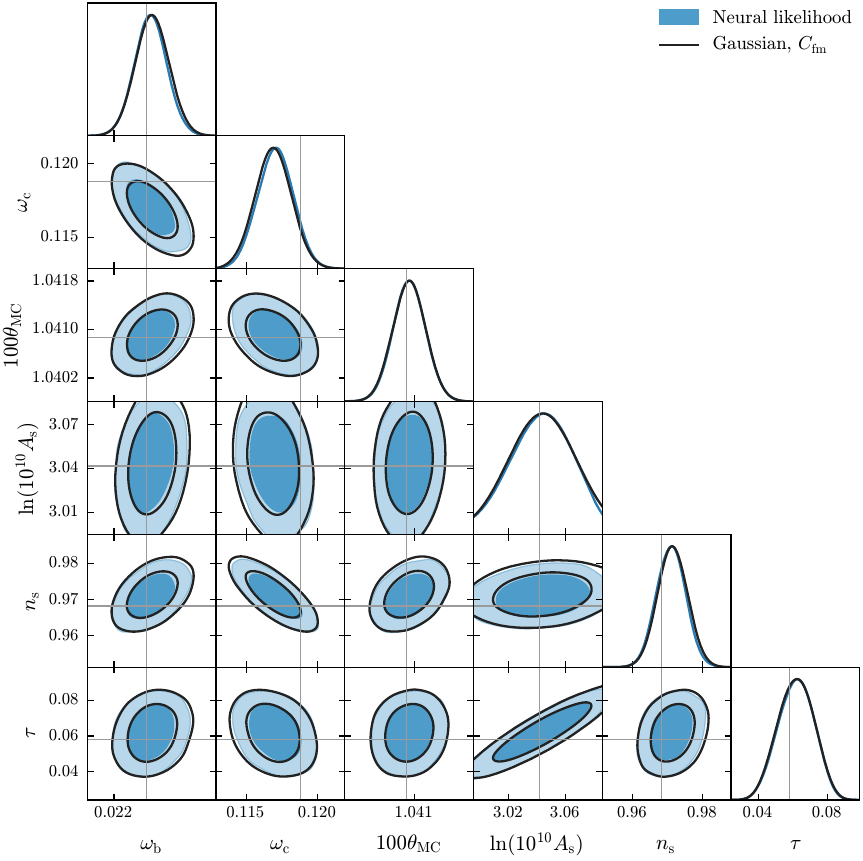}
\caption{Posterior of the six cosmological parameters for one
simulated observation, joint $TTTEEE$ analysis. Blue: neural likelihood.
Black: Gaussian reference with $\Cfm$ on the same completed summary.
Contours enclose $68\%$ and $95\%$ of the posterior; grey lines mark the
true parameters. All 23 parameters are shown in
figure~\ref{fig:nle-calibration} of appendix~\ref{app:likelihood-supplement}, and
table~\ref{tab:nle-gaussian} summarises all parameters.}
\label{fig:nle-posterior}
\end{figure}

For each parameter $i$, we define the shift $\Delta_i$ in the posterior mean as in equation~\eqref{eq:compression-mean-shift}, now comparing the NLE posterior with the Gaussian reference posterior. We also compute the ratio of their standard deviations, $R_i=\sigma_{i,\rm NLE}/\sigma_{i,G}$. Table~\ref{tab:nle-gaussian} summarises both for all parameters of the four data combinations, and figure~\ref{fig:nle-posterior} shows the cosmological posterior of the joint analysis. The two analyses agree closely. No posterior mean moves by more than $0.14\sigma_G$, and no marginal standard deviation changes by more than $5\%$. This holds for the foreground and calibration parameters as well as for the cosmological ones. The largest shifts are in $n_{\rm s}$ and $A^{T}_{\rm dust}$ for $TT$ and in $A^{T}_{\rm dust}$ and $\omega_{\rm c}$ for $TTTEEE$. The Monte Carlo errors are about $0.01\sigma_G$ on the shifts and $1\%$ on the ratios, so the largest differences exceed their Monte Carlo uncertainties.

\begin{table}[tbp]
\centering
\small
\setlength{\tabcolsep}{5pt}
\renewcommand{\arraystretch}{1.12}
\begin{tabular}{@{}lrcccccc@{}}
\hline
 & & \multicolumn{3}{c}{NLE vs.\ Gaussian reference}
   & \multicolumn{3}{c}{Exact Gaussian likelihood control}\\
Data comb. & $N_\theta$ & $\max|\Delta_i|$ & rms\,$\Delta_i$ & $\max|R_i-1|$
   & $\max|\Delta_i|$ & rms\,$\Delta_i$ & $\max|R_i-1|$\\
\hline
$TT$     & 21 & 0.137 & 0.060 & 2.9\% & 0.098 & 0.041 & 3.1\%\\
$TE$     & 16 & 0.077 & 0.036 & 2.9\% & 0.061 & 0.029 & 2.5\%\\
$EE$     & 14 & 0.072 & 0.033 & 4.9\% & 0.048 & 0.023 & 2.4\%\\
$TTTEEE$ & 23 & 0.136 & 0.077 & 4.0\% & 0.159 & 0.077 & 6.4\%\\
\hline
\end{tabular}
\caption{Differences between posteriors for one simulated observation, over all inferred parameters. \emph{Left:} NLE trained on forward-model simulations compared with the Gaussian reference. \emph{Right:} NLE trained on compressed summaries drawn directly from the Gaussian reference (section~\ref{sec:exact-likelihood-control}), for which exact recovery would give $\Delta_i=0$ and $R_i=1$. Shifts are in units of the Gaussian posterior standard deviation. Monte Carlo errors are about 0.01 on the shifts and $1\%$ on the ratios.}
\label{tab:nle-gaussian}
\end{table}

We compare the joint posteriors by their symmetrised Kullback--Leibler divergence, estimated from the posterior samples without a Gaussian approximation (appendix~\ref{app:likelihood-supplement}). It is $0.12$, $0.04$, $0.05$ and $0.17$\,nat for $TT$, $TE$, $EE$ and $TTTEEE$. In the scale of section~\ref{sec:compression-validation}, these values correspond to a single shift of $0.3$--$0.6\sigma$ along one direction of a 14- to 23-dimensional space, or to shifts of about $0.1\sigma$ in every direction. The least well matched combination of parameters is found in $EE$: along a combination of the polarised dust amplitude and the relative calibrations, the NLE standard deviation is $1.10\pm0.01$ times the Gaussian one (appendix~\ref{app:likelihood-supplement}).

For this simulated sky the marginal means and widths of the NLE and Gaussian reference posteriors agree closely across all 23 parameters, with small, measurable differences in the joint distribution. Section~\ref{sec:validation} tests coverage over repeated skies. Section~\ref{sec:likelihood-interpretation} examines the scale and origin of the differences between the two likelihoods.

\subsection{Posterior coverage tests}
\label{sec:validation}

Credible regions have nominal coverage if they contain the input parameters with the stated frequency over repeated draws from the prior and the forward model. We draw 200 parameter vectors from the prior and simulate one independent sky for each, separately from training and validation. For each sky we run compression, neural likelihood evaluation and posterior sampling for all four data combinations. The same 200 skies thus yield 800 posteriors.

For each parameter $i$ and observation $n$, we compute the pull
\begin{equation}
 z_{i}^{(n)}=\frac{\theta_{i,\rm true}^{(n)}
        -\langle\theta_i\rangle^{(n)}}{\sigma_i^{(n)}},
 \label{eq:pull}
\end{equation}
the signed difference between the true value and the posterior mean in units of the posterior standard deviation. For exact posteriors, the pulls have zero mean and unit variance over repeated draws from the prior and the forward model. This result requires neither the estimated power spectra nor the posteriors to be Gaussian (appendix~\ref{app:calibration}). With 200 observations, the mean pull is determined to $\pm0.07$ and the standard deviation to about $\pm0.05$. For a single parameter, the test is therefore sensitive to a bias of about $0.15\sigma$ and to an error of about $10\%$ in the posterior width.

The pull statistics are consistent with their expected values (appendix~\ref{app:calibration}). We also use simulation-based calibration \cite{Talts2018} to test the marginal coverage of the $50$, $68$, $90$ and $95\%$ central credible intervals. After correcting for multiple comparisons, we find no significant departures from nominal coverage.

\begin{figure}[tbp]
\centering
\includegraphics[width=0.78\linewidth]{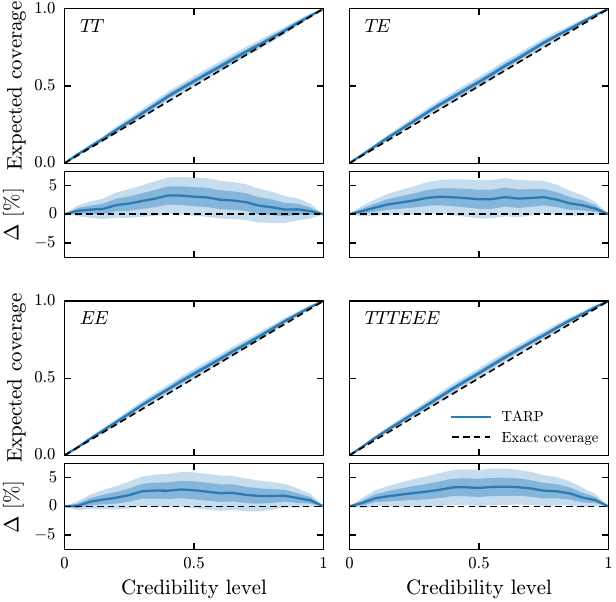}
\caption{Joint coverage of the NLE posteriors over 200 simulated observations. For each data combination, the upper panel shows the expected coverage of the TARP credible regions of the full posterior (blue line) against the credibility level, and the lower panel the difference between the two, $\Delta$, in percentage points. The dark and light blue bands are the $1\sigma$ and $2\sigma$ uncertainties at each level, from resampling the 200 simulated observations; the black dashed line marks exact coverage. The text assesses agreement with the $95\%$ band that holds simultaneously over all 21 levels.}
\label{fig:tarp}
\end{figure}

We test joint coverage using the Tests of Accuracy with Random Points (TARP) method \cite{Lemos2023}, applied to the full posterior and separately to the cosmological and nuisance parameters. Figure~\ref{fig:tarp} shows the results for the full posterior. In all twelve cases, the nominal coverage lies within the $95\%$ band that holds simultaneously over the 21 credibility levels tested. All 800 posteriors enter these tests (appendix~\ref{app:calibration}).

Averaged over the training prior, both the marginal and joint tests are consistent with nominal coverage at the precision of 200 skies. The shifts measured for the single sky in section~\ref{sec:controlled-likelihoods} are smaller than the resolution of the pull test. We examine them directly below.

\subsection{Origin of the differences from the Gaussian reference}
\label{sec:likelihood-interpretation}

Since both likelihoods are evaluated on the same compressed summary, two effects can contribute to the posterior differences. Training with finite simulations can introduce error in the neural likelihood, and the Gaussian reference may not fully describe the sampling distribution of the summaries. To test the accuracy of the former, we conduct an experiment with compressed data that are generated with a strictly Gaussian distribution, equivalent to the pseudo-power spectra coming from the Gaussian reference model.

\subsubsection{Exact Gaussian likelihood control}
\label{sec:exact-likelihood-control}

For each of the 100,000 parameter vectors used in section~\ref{sec:neural-training}, we draw a compressed summary $\mathbf t$ directly from $L_G(\mathbf t\mid\theta)$ by adding Gaussian noise with covariance $\Ct=\mathbf B\Cfm\mathbf B^{\mathsf T}=\mathbf I$ to the compressed theoretical mean $\boldsymbol\mu_t(\theta)$. We train a new network ensemble using the same architecture and training procedure as for the map-based forward-model simulations. The Gaussian likelihood is exact by construction in this control, so we can measure the network error directly.

The control ensemble closely approximates the target Gaussian likelihood. At the fiducial point, the Kullback--Leibler divergence from $L_G$ to the learned likelihood is $0.10$, $0.08$, $0.03$ and $0.20$\,nat for $TT$, $TE$, $EE$ and $TTTEEE$, respectively. The errors grow with the dimension of the summary, from 20 components for $EE$ to 32 for $TTTEEE$, but are generally small. The corresponding posterior shifts are listed on the right of table~\ref{tab:nle-gaussian}. They reach $0.16\sigma$ in the means and $6.4\%$ in the widths, with symmetrised divergences from the exact posterior of $0.09$, $0.04$, $0.04$ and $0.19$\,nat.

Even on the known Gaussian target, training produces posterior shifts of the same order as those in section~\ref{sec:controlled-likelihoods}. Differences of order $0.1\sigma$ in the posterior means are therefore consistent with the network error measured in this control.

\subsubsection{Comparison with forward-model simulations}

To test the scatter predicted by the Gaussian reference, we turn to the map simulations. We generate 1,000 independent skies at the fiducial point and compare their compressed spectra with the reference. If $\mathbf t\sim L_G$, the whitened summary $\mathbf x=\Ct^{-1/2}[\mathbf t-\boldsymbol\mu_t(\theta_*)]$ has zero mean and unit covariance, where $\boldsymbol\mu_t$ and $\Ct$ are the mean and covariance of the Gaussian reference in summary space.

The mean is close to the prediction. The norm of the mean of $\mathbf x$ is $0.27$, $0.14$, $0.15$ and $0.26$ for $TT$, $TE$, $EE$ and $TTTEEE$, where $0.18$, $0.16$, $0.15$ and $0.19$ are expected from the noise of 1,000 simulations. A small offset is present in $TT$ and $TTTEEE$. In these two combinations the dust regularisation contributes a known shift of norm $0.08$ in the same units (appendix~\ref{app:numerics}). The offset is a small fraction of the scatter of a single realisation.

The scatter is slightly larger than predicted. The statistic $Q=\mathbf x^{\mathsf T}\mathbf x$ should average to the dimension of the summary. We find $31.6\pm0.3$ for 29 components in $TT$, $26.3\pm0.2$ for 25 in $TE$, $21.2\pm0.2$ for 20 in $EE$ and $34.7\pm0.3$ for 32 in $TTTEEE$. The mean squared norm thus exceeds the Gaussian prediction by $5$--$9\%$. The excess is not spread evenly. To locate it without overfitting, we split the simulations into two halves, find the direction of largest variance in one half and measure the variance along it in the other. In $TT$, the variance along this direction is $1.9$ times that of the Gaussian reference ($1.88\pm0.11$ and $1.97\pm0.14$ for the two splits). In $TE$ and $TTTEEE$ the ratio is $1.6$. In $EE$ no single direction stands out. Along these directions, the skewness and kurtosis show no established departure from a Gaussian shape; the clearest hint is an excess kurtosis of $0.5$ in $TE$ (appendix~\ref{app:likelihood-supplement}). The clearest discrepancy along these directions is in the variance.

The leading $TT$ direction combines the $100\times143$, $143\times143$ and $143\times217$ spectra over a broad multipole range. The $TE$ direction is dominated by $100\times143$ at low multipoles (appendix~\ref{app:likelihood-supplement}). The excess measures how much the semi-analytic covariance $\Cfm$ underestimates the variance along these directions. Its calculation represents inhomogeneous noise by its mean spectrum and approximates the mask coupling. The present test measures their combined effect with the other covariance approximations. For the leading $TT$ direction, dust regularisation changes the predicted variance by less than $0.05\%$ (appendix~\ref{app:numerics}).

The neural likelihood reproduces this excess scatter. Draws from it at the fiducial point have variance ratios of $2.0$ and $1.6$ along the $TT$ and $TE$ directions, as in the forward model. In $TTTEEE$ the neural likelihood gives $1.6$--$1.8$ where the forward model gives $1.5$--$1.6$. It recovers the excess and slightly overestimates it in one of the two splits. In $TT$, $TE$ and $TTTEEE$, draws from the control ensemble have variance ratios of $0.94$--$0.98$, close to the unit value of their Gaussian target.

\begin{figure}[tbp]
\centering
\includegraphics[width=\linewidth]{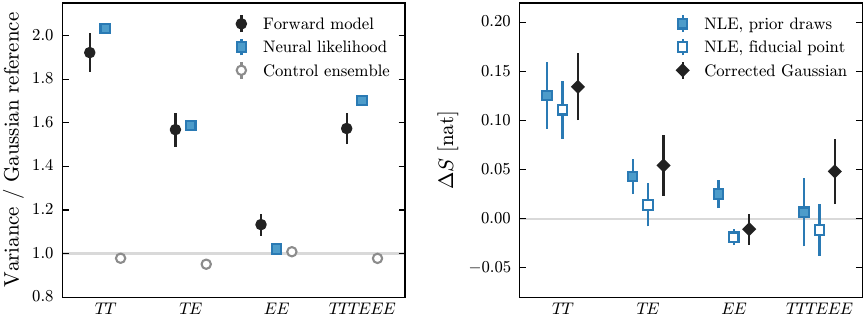}
\caption{What the neural likelihood learns. \emph{Left panel.} Variance along the direction of largest excess relative to the Gaussian reference, averaged over the two splits. The forward-model simulations (filled circles) show an excess in $TT$, $TE$ and $TTTEEE$ that the neural likelihood (blue squares) recovers. The control ensemble trained on Gaussian summaries (open circles) gives variance ratios close to unity. \emph{Right panel.} Mean log-likelihood gain over the Gaussian reference, equation~\eqref{eq:predictive-score}, for the NLE on simulations drawn from the prior and at the fiducial point, and for a Gaussian with the variance corrected along the leading direction at the fiducial point. Error bars are Monte Carlo errors.}
\label{fig:variance-direction}
\end{figure}

We compare the two likelihoods on independent simulations using their mean difference in log density,
\begin{equation}
 \Delta S=\left\langle\ln\widehat L(\mathbf t\mid\theta)
        -\ln L_G(\mathbf t\mid\theta)\right\rangle_{\rm sim}
   =D_{\rm KL}\!\left(p_{\rm sim}\,\Vert\,L_G\right)
   -D_{\rm KL}\!\left(p_{\rm sim}\,\Vert\,\widehat L\right).
 \label{eq:predictive-score}
\end{equation}
Here $p_{\rm sim}(\mathbf t\mid\theta)$ is the conditional density of the compressed summaries generated by the forward model. Its contribution cancels in the difference of the two KL divergences. A positive $\Delta S$ indicates that the neural likelihood is closer to the forward model. For simulations drawn from the prior, we also average this difference over $\theta\sim\pi(\theta)$. We evaluate it on two sets of 1,000 simulations that the networks have not seen in training. Over simulations drawn from the prior, $\Delta S=+0.13\pm0.03$, $+0.04\pm0.02$, $+0.03\pm0.01$ and $+0.01\pm0.04$\,nat for $TT$, $TE$, $EE$ and $TTTEEE$. Over simulations at the fiducial point, $\Delta S=+0.11\pm0.03$, $+0.01\pm0.02$, $-0.02\pm0.01$ and $-0.01\pm0.03$\,nat. The first set matches the distribution on which the networks were trained; the second matches the point at which the variance was measured. In both sets, the neural likelihood describes the forward model better than the Gaussian reference in $TT$. In $TE$, $EE$ and $TTTEEE$ neither set resolves a consistent difference between the two likelihoods. Figure~\ref{fig:variance-direction} compares these gains with those obtained by correcting the Gaussian variance along the leading direction alone (appendix~\ref{app:likelihood-supplement}).

To measure the effect on parameter uncertainties, we correct the reference covariance along the leading direction and recompute the Fisher errors at the fiducial point. The largest change among cosmological parameters is $0.3\%$ for $TT$, $0.4\%$ for $TE$ and $0.8\%$ for $TTTEEE$. Across all parameters the largest change is $1.1\%$. A variance error of nearly a factor of two along one direction thus changes the parameter uncertainties by about one per cent, which is how the forward model can differ measurably from the Gaussian reference while the two posteriors agree. Section~\ref{sec:realplanck} turns to the Planck data.
\providecommand{\Cfm}{\mathbf C_{\rm fm}}
\providecommand{\Chlp}{\mathbf C_{\rm HLP}}
\providecommand{\Ct}{\mathbf C_{t}}

\section{Application to Planck PR4 data}
\label{sec:realplanck}

\subsection{Cosmological constraints and posterior differences}
\label{sec:realplanck-constraints}

\begin{figure}[htbp]
\centering
\includegraphics[width=\linewidth]{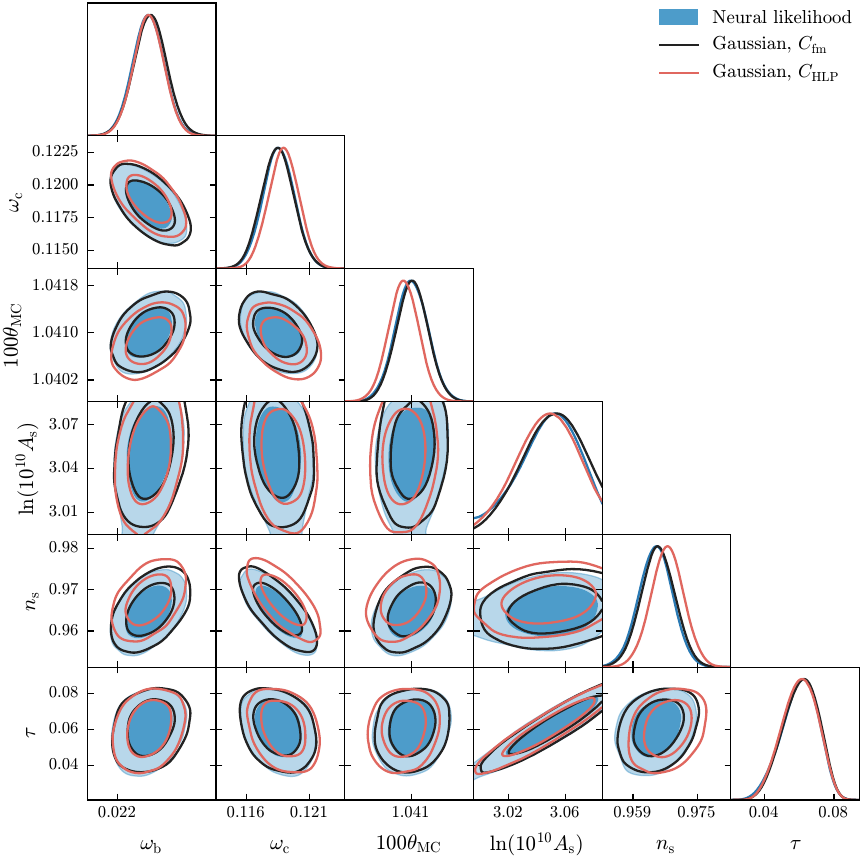}
\caption{Constraints on the six cosmological parameters from the joint $TTTEEE$ analysis of Planck PR4. Blue shows the NLE posterior, black the Gaussian reference with $\Cfm$, and red the Gaussian likelihood with the HiLLiPoP covariance $\Chlp$. Contours enclose $68\%$ and $95\%$ of the posterior.}
\label{fig:s7-constraints}
\end{figure}

\begin{figure}[htbp]
\centering
\includegraphics[width=0.75\linewidth]{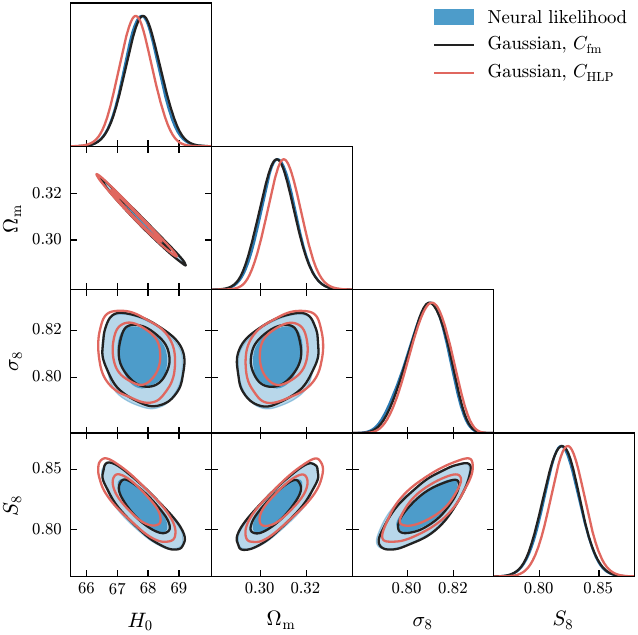}
\caption{As figure~\ref{fig:s7-constraints}, for the derived parameters
$H_0$, $\Omega_{\rm m}$, $\sigma_8$ and $S_8$.}
\label{fig:s7-derived}
\end{figure}

In this section we apply the neural likelihoods of section~\ref{sec:neural-training}
to the Planck PR4 spectra, using the same compression, trained networks
and priors as in the simulated-sky tests. Figures~\ref{fig:s7-constraints}
and~\ref{fig:s7-derived} show the joint $TTTEEE$ posteriors, and
table~\ref{tab:s7-params} gives the corresponding constraints on the six
sampled cosmological parameters and four derived parameters, $H_0$,
$\Omega_{\rm m}$, $\sigma_8$ and $S_8\equiv\sigma_8(\Omega_{\rm m}/0.3)^{1/2}$. We marginalise over the foreground and calibration parameters when reporting the cosmological constraints. The constraints obtained separately from $TT$, $TE$ and $EE$ are given in
figure~\ref{fig:s7-four} of appendix~\ref{app:removal}.

We compare the NLE posterior against those from full-spectrum Gaussian likelihoods assuming either the forward-model covariance $\Cfm$ or the published HiLLiPoP covariance $\Chlp$. All three analyses use the same high-$\ell$ spectra and 
priors, including $\tau=0.058\pm0.013$. The NLE posterior agrees closely with that of the Gaussian reference
using $\Cfm$. Across all ten cosmological parameters, the posterior
means differ by at most $0.15\sigma$ and the standard deviations by
at most $4\%$. The differences are larger when comparing NLE with
the Gaussian likelihood using $\Chlp$, reaching $0.7\sigma$ in
the mean of $n_{\rm s}$ and $8\%$ in the standard deviation of
$\theta_{\rm MC}$.

\begin{table}[tbp]
\centering
\begin{tabular}{lccc}
\hline
Parameter & NLE & Gaussian, $\Cfm$ & Gaussian, $\Chlp$\\
\hline
$\omega_{\rm b}$ & $0.02226 \pm 0.00013$ & $0.02228 \pm 0.00014$ & $0.02226 \pm 0.00013$\\
$\omega_{\rm c}$ & $0.1185 \pm 0.0012$ & $0.1185 \pm 0.0013$ & $0.1190 \pm 0.0012$\\
$100\theta_{\rm MC}$ & $1.04100 \pm 0.00028$ & $1.04102 \pm 0.00028$ & $1.04086 \pm 0.00026$\\
$\ln(10^{10}A_{\rm s})$ & $3.048 \pm 0.020$ & $3.049 \pm 0.020$ & $3.046 \pm 0.020$\\
$n_{\rm s}$ & $0.9647 \pm 0.0042$ & $0.9653 \pm 0.0042$ & $0.9675 \pm 0.0041$\\
$\tau$ & $0.060 \pm 0.010$ & $0.061 \pm 0.010$ & $0.060 \pm 0.010$\\
\hline
$H_0$ & $67.79 \pm 0.55$ & $67.84 \pm 0.57$ & $67.60 \pm 0.54$\\
$\Omega_{\rm m}$ & $0.3079 \pm 0.0075$ & $0.3073 \pm 0.0077$ & $0.3105 \pm 0.0073$\\
$\sigma_8$ & $0.8081 \pm 0.0085$ & $0.8086 \pm 0.0084$ & $0.8097 \pm 0.0083$\\
$S_8$ & $0.819 \pm 0.015$ & $0.818 \pm 0.015$ & $0.824 \pm 0.014$\\
\hline
\end{tabular}
\caption{Constraints from the joint $TTTEEE$ analysis of Planck PR4
high-$\ell$ data: posterior means and standard deviations. The two
Gaussian columns use the full spectra. All three analyses share the
priors, including $\tau=0.058\pm0.013$. The posterior of
$\ln(10^{10}A_{\rm s})$ retains appreciable density at the upper bound
of its flat prior, so the uncertainties of $\ln(10^{10}A_{\rm s})$ and
$\tau$ are to be read within the adopted prior range.}
\label{tab:s7-params}
\end{table}

To understand the differences in table~\ref{tab:s7-params},
we repeat the compression test of
section~\ref{sec:compression-validation} on the Planck data.
With the compressed summaries fixed, we can then isolate
the effect of replacing the Gaussian reference with the
neural likelihood. We also compare the two Gaussian
likelihoods using $\Cfm$ and $\Chlp$ on the full spectra,
since the compression was constructed and validated with
$\Cfm$. For each comparison, table~\ref{tab:s7-origin}
reports the largest shift among the six sampled
cosmological parameter means.

\begin{table}[tbp]
\centering
\begin{tabular}{lcccc}
\hline
Change & $TT$ & $TE$ & $EE$ & $TTTEEE$ \\
\hline
Compression (Gaussian, $\Cfm$) & 0.02 & 0.03 & 0.03 & 0.02 \\
Gaussian $\to$ neural likelihood (same summary) & 0.21 & 0.05 & 0.05 & 0.15 \\
Covariance $\Cfm\to\Chlp$ (Gaussian, full spectra) & 0.32 & 0.50 & 0.38 & 0.54 \\
\hline
\end{tabular}
\caption{Largest shift among the six cosmological posterior means when
one element of the analysis is changed (figure~\ref{fig:s7-grid} shows
every parameter), in units of the posterior standard deviation of the
Gaussian reference with $\Cfm$ on the completed summary, which equals that from the full spectra to within
$1\%$. The Monte Carlo error of each entry is about $0.01$--$0.02$.}
\label{tab:s7-origin}
\end{table}

For all four data combinations, compression changes the posterior means of the cosmological parameters by at most $0.03\sigma$ and their standard deviations by at most $1\%$. Even in the joint analysis, where $29\,758$ spectral elements are compressed into 32 components, the cosmological constraints are almost unchanged.
This confirms on the Planck data the results obtained with simulated data in section~\ref{sec:compression-validation}. Replacing the Gaussian reference with the neural likelihood has a slightly larger effect, with the largest shift in the cosmological posterior means
being $0.21\sigma$ in $TT$.

The largest differences arise when we replace $\Cfm$ with $\Chlp$
in the Gaussian likelihood. The maximum shift in the cosmological
posterior means ranges from $0.32\sigma$ in $TT$ to $0.54\sigma$
in $TTTEEE$. In the joint analysis, using $\Chlp$ reduces the
posterior standard deviations of most cosmological parameters
by $3$--$6\%$. Of the three effects examined, the choice of
covariance therefore has the greatest impact on the inferred
cosmological parameters.

\subsection{Predictive checks and a discrepant temperature contrast}
\label{sec:realplanck-predictive}

\begin{figure}[htbp]
\centering
\includegraphics[width=\linewidth]{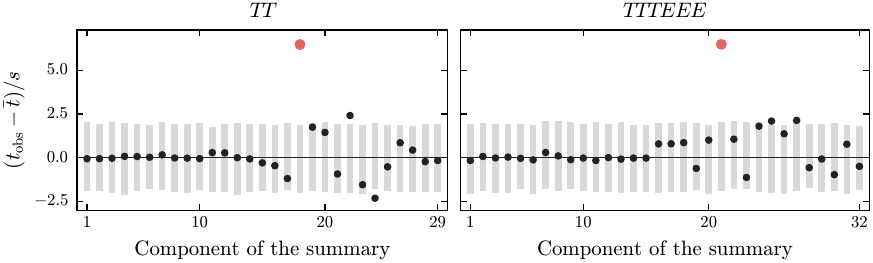}
\caption{Posterior predictive check for $TT$ and $TTTEEE$. Each point is one
component of the observed summary, shown as its distance from the mean of
500 simulated observations drawn from the posterior predictive
distribution, in units of their standard deviation. Grey bars mark the
central $95\%$ range of the simulations. One component (red) lies $6.5$
standard deviations away; $TE$ and $EE$ have no such component.}
\label{fig:s7-ppc}
\end{figure}

We test whether the forward model describes the Planck data using posterior predictive checks (PPCs) \cite{Gelman1996PPC}. For each data combination, we draw 500 samples from the NLE posterior and run
the forward model once for each sample. We then compress the resulting spectra and compare them with the compressed Planck data. For each of the 501 summaries, its squared Mahalanobis distance is computed using the mean and covariance estimated from the other 500 summaries (appendix~\ref{app:planck-spectra}). Figure~\ref{fig:s7-ppc} shows the posterior predictive results for the individual summary components in $TT$ and $TTTEEE$.

The PPCs show good agreement for $TE$ and $EE$, but reveal a discrepancy in the temperature data. In order of increasing Mahalanobis distance, the Planck data rank $85/501$ and $119/501$ for $TE$ and $EE$, respectively, compared with $501/501$ for $TT$ and $500/501$ for $TTTEEE$. Figure~\ref{fig:s7-ppc}  shows that the discrepancy is dominated by a single summary component, for which the Planck data lie $6.5$ standard
deviations from the posterior predictive mean in both
$TT$ and $TTTEEE$.

\begin{figure}[htbp]
\centering
\includegraphics[width=\linewidth]{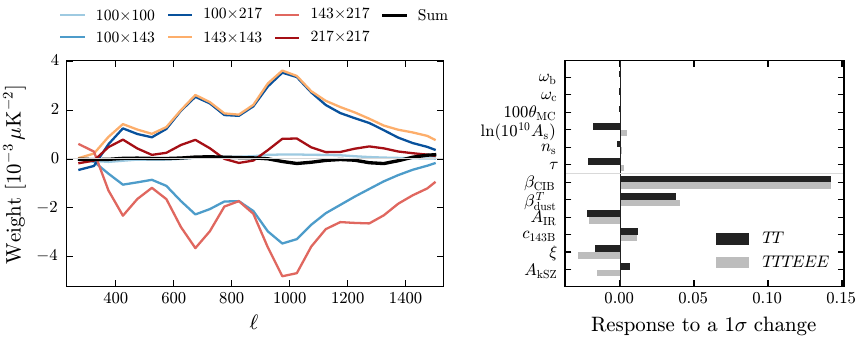}
\caption{The discrepant component of $TT$. \emph{Left:} its weights on
the six temperature cross-spectra, averaged in bins of 50 multipoles,
and their sum over frequency (black), which nearly vanishes: the common
CMB signal is strongly suppressed. The corresponding component of
$TTTEEE$ has almost the same temperature weights. \emph{Right:} change
of the component, in units of its standard deviation, when one parameter
moves by one posterior standard deviation.}
\label{fig:s7-direction}
\end{figure}
As the compression is linear, each summary component is given by
$t_j=\sum_i B_{ji}(d_i-\mu_{*,i})$. We can therefore trace the
discrepant component back to the original spectra. Figure~\ref{fig:s7-direction} shows its weights on the six
temperature cross-spectra. These weights are nearly identical
for $TT$ and $TTTEEE$ and are concentrated over
$500\lesssim\ell\lesssim1500$. The discrepant component, which
we denote by $t_\times$, is well approximated by
\begin{equation}
 t_\times\;\simeq\;\sum_\ell w_\ell\left(
 \delta D_\ell^{100\times217}+\delta D_\ell^{143\times143}
 -\delta D_\ell^{100\times143}-\delta D_\ell^{143\times217}\right),
 \label{eq:tcross}
\end{equation}
where $\delta D_\ell^{a\times b}$ is the difference between the
spectrum of frequency pair $a\times b$ and its prediction at
the fiducial parameters, and $w_\ell$ is the multipole-dependent weight of this combination. This approximation accounts for $95\%$ of the squared weight in this multipole range. It has the frequency dependence of the cross-spectrum between the two difference maps $100-143$ and $217-143$, and we refer to it as the temperature contrast. The common CMB signal cancels in these differences, whereas foreground emission and relative calibration errors need not. The actual weights exhibit nearly complete cancellation: the median ratio of the absolute sum over frequencies to the sum of the absolute weights is $0.8\%$ for $TT$ and $0.3\%$ for $TTTEEE$.

The right panel of figure~\ref{fig:s7-direction} shows how
$t_\times$ responds to changes in the model parameters.
Varying any cosmological parameter by one posterior standard deviation, while keeping the other parameters fixed, changes $t_\times$ by at most $0.02$ of its predictive standard deviation. The response to $\beta_{\rm CIB}$ is larger ($0.14$). This confirms that the contrast is primarily sensitive to foregrounds and relative calibration rather than cosmology.

\subsection{Evidence comparison}
\label{sec:realplanck-evidence}

We use the Bayesian evidence to compare how well the different likelihoods describe the Planck data. For a fair comparison, we use the same compressed Planck data, parameters and priors (table~\ref{tab:neural-parameters}) and retain the normalisation of each likelihood. We report the natural logarithms of the evidence ratios in nats (for reference, $2.3$\,nat corresponds to an evidence ratio of approximately ten). Table~\ref{tab:s7-likelihoods} defines the four likelihoods we compare. Three are Gaussian and differ only in their covariance matrices, $\Chlp$, $\Cfm$ and $\boldsymbol\Sigma_*$. The latter is estimated from samples drawn from the neural likelihood at the fiducial point $\theta_*$. By introducing this third Gaussian likelihood, we can isolate the contribution of the covariance learned by the NLE. All three Gaussian likelihoods use fixed covariance matrices \cite{Carron2013}. The fourth likelihood is the NLE itself.

\begin{table}[H]
\centering
\small
\renewcommand{\arraystretch}{1.25}
\begin{tabular}{@{}llll@{}}
\hline
Evidence & Likelihood & Density $p_M(\mathbf t\mid\theta)$ & Scatter\\
\hline
$Z_{\rm HLP}$ & Gaussian with $\Chlp$ &
 $\mathcal N\!\left[\mathbf t;\,\boldsymbol\mu_t(\theta),\,\mathbf B\Chlp\mathbf B^{\mathsf T}\right]$ &
 published covariance\\
$Z_G$ & Gaussian reference &
 $\mathcal N\!\left[\mathbf t;\,\boldsymbol\mu_t(\theta),\,\mathbf B\Cfm\mathbf B^{\mathsf T}\right]$ &
 forward-model covariance\\
$Z_\Sigma$ & Gaussian with $\boldsymbol\Sigma_*$ &
 $\mathcal N\!\left[\mathbf t;\,\boldsymbol\mu_t(\theta),\,\boldsymbol\Sigma_*\right]$ &
 covariance of $\widehat L$ at $\theta_*$\\
$Z_{\rm NLE}$ & Neural likelihood &
 $\widehat L(\mathbf t\mid\theta)$, equation~\eqref{eq:neural-ensemble-density} &
 learned from simulations\\
\hline
\end{tabular}
\caption{The four likelihoods used in the evidence comparison. For the linear summary $\mathbf t=\mathbf B(\mathbf d-\boldsymbol\mu_*)$, the mean of the Gaussian likelihoods is $\boldsymbol\mu_t(\theta)=\mathbf B[\boldsymbol\mu(\theta)-\boldsymbol\mu_*]$. The three Gaussian covariance matrices are held fixed as $\theta$ varies, while the covariance of the neural likelihood can depend on $\theta$.}
\label{tab:s7-likelihoods}
\end{table}

To identify the origin of the evidence difference between the NLE and the Gaussian likelihood with $\Chlp$, we decompose their log-evidence ratio as
\begin{equation}
 \ln\frac{Z_{\rm NLE}}{Z_{\rm HLP}}
 =
 \ln\frac{Z_G}{Z_{\rm HLP}}
 +\ln\frac{Z_\Sigma}{Z_G}
 +\ln\frac{Z_{\rm NLE}}{Z_\Sigma}.
 \label{eq:evidence-decomposition}
\end{equation}
The first two terms isolate the effects of changing the covariance, while the last measures the contribution of the remaining differences between the Gaussian likelihood and the NLE.

\begin{table}[tbp]
\centering
\small
\setlength{\tabcolsep}{5pt}
\begin{tabular}{@{}llcccccc@{}}
\hline
 & & \multicolumn{2}{c}{$TT$} & \multicolumn{2}{c}{$TTTEEE$} & $TE$ & $EE$\\
Ratio & Change & full & marg. & full & marg. & full & full\\
\hline
$\ln(Z_G/Z_{\rm HLP})$ & $\Chlp\to\Cfm$ & $+7.84$ & $-0.50$ & $+9.36$ & $+0.19$ & $+2.40$ & $+1.25$\\
$\ln(Z_\Sigma/Z_G)$ & $\Cfm\to\boldsymbol\Sigma_*$ & $+2.24$ & $+2.17$ & $+1.25$ & $+1.32$ & $+0.21$ & $+0.12$\\
$\ln(Z_{\rm NLE}/Z_\Sigma)$ & Gaussian $\to$ neural & $+2.19$ & $+0.14$ & $+2.09$ & $+0.18$ & $-0.16$ & $-0.08$\\
\hline
$\ln(Z_{\rm NLE}/Z_{\rm HLP})$ & total & $+12.26$ & $+1.81$ & $+12.71$ & $+1.69$ & $+2.45$ & $+1.30$\\
\hline
\end{tabular}
\caption{Log-evidence ratios (in nats) for the likelihoods defined in table~\ref{tab:s7-likelihoods}. Positive values favour the likelihood in the numerator. ``Full'' uses all components of the compressed Planck data, while ``marg.'' marginalises the discrepant component $t_\times$. The last row gives the total log-evidence ratio between the NLE and the Gaussian likelihood with $\Chlp$. The Monte Carlo errors are below $0.03$\,nat for the marginalised results and $0.08$\,nat for the full results. For the full summary, the estimation of $\boldsymbol\Sigma_*$ introduces an additional uncertainty of about $0.3$\,nat in $TT$ and $0.2$\,nat in $TTTEEE$ in the second and third rows, but does not affect their sum (appendix~\ref{app:removal}).}
\label{tab:s7-evidence}
\end{table}

Table~\ref{tab:s7-evidence} shows that the evidence for the full compressed Planck data favours the NLE over the Gaussian likelihood with $\Chlp$ by $12.3$\,nat in $TT$ and $12.7$\,nat in $TTTEEE$. Given these large differences, we suspect that the Gaussian likelihood with $\Chlp$ is heavily penalised by the discrepant component $t_\times$ identified by the PPCs. We therefore repeat the comparison with $t_\times$ marginalised. The log-evidence ratios decrease by $10.5$ and $11.0$\,nat, respectively, confirming that most of the preference comes from this single component. Compared with $\Cfm$, $\Chlp$ predicts a smaller standard deviation for $t_\times$, by $15\%$ in $TT$ and $17\%$ in $TTTEEE$. This helps explain why the discrepant value is more strongly penalised when using $\Chlp$.

After marginalising $t_\times$, only a weak preference for the NLE over the Gaussian likelihood with $\Chlp$ remains, with log-evidence ratios of $1.8$ and $1.7$\,nat (evidence ratios of approximately 6 and 5) for $TT$ and $TTTEEE$, respectively. To understand what the NLE has learned, we compare it with the Gaussian reference using $\Cfm$. The log-evidence ratios are $2.3$ and $1.5$\,nat, of which $2.2$ and $1.3$\,nat are recovered simply by using the corresponding submatrix of $\boldsymbol\Sigma_*$ in the Gaussian likelihood. The remaining differences contribute less than $0.2$\,nat in each case. In $TE$ and $EE$, the log-evidence ratios between the NLE and the Gaussian reference are close to zero. The main advantage of the NLE is that it learns the likelihood function, which in this case turns out to be close to Gaussian.

Our compression whitens the data with respect to $\Cfm$, so that $\mathbf B\Cfm\mathbf B^{\mathsf T}=\mathbf I$. The NLE instead captures different variances and correlations between the summary components. For example, it gives a correlation coefficient of $-0.26$ between components 20 and 24 in $TT$. To examine the combined effect of these differences, we diagonalise $\boldsymbol\Sigma_*$ after marginalising $t_\times$. Along the leading eigenvector, the variance is nearly twice that predicted by $\Cfm$ in both $TT$ and $TTTEEE$. This is consistent with direct measurements from the independent simulations of section~\ref{sec:likelihood-interpretation}. The Planck data have relatively large residuals along this eigenvector, so the additional variance captured by the NLE increases the likelihood of the observed data (appendix~\ref{app:removal}).

Taken together, these results indicate that the Gaussian approximation remains effective for the high-$\ell$ Planck analysis, but that an accurate covariance is important. The NLE captures additional variance and correlations that are not fully described by the semi-analytic covariance. Using the covariance captured by the NLE in a Gaussian likelihood recovers nearly all of its evidence gain after marginalising $t_\times$. This demonstrates the value of SBI in capturing statistical properties of the data that are difficult to calculate analytically, even in a regime where the Gaussian approximation works well.

\subsection{Impact of the discrepancy}
\label{sec:realplanck-impact}

We now examine how marginalising $t_\times$ affects the parameter constraints. In the joint NLE analysis, the CIB spectral index $\beta_{\rm CIB}$ changes from $1.832\pm0.068$ to $1.758\pm0.057$, with a similar change in $TT$. The published HiLLiPoP analysis \cite{Tristram2024} also finds an upward shift in $\beta_{\rm CIB}$, from a prior of $1.75\pm0.06$ to a posterior of $1.85\pm0.06$ (table~A.1 of that work). We reproduce this shift using the Gaussian likelihood with $\Chlp$ on the high-$\ell$ spectra alone. In our NLE analysis, this shift is largely driven by $t_\times$, even though the posterior uncertainty remains comparable to the prior width.

Although $\beta_{\rm CIB}$ responds to the discrepancy, varying it alone cannot remove the residual. We recover the same discrepancy using the published Planck spectra and the official HiLLiPoP code. Alternative frequency scalings of Galactic dust can substantially reduce the residual, although the results also depend on the other foreground and calibration parameters. Our tests of dust frequency scaling and molecular-cloud masks also do not identify a unique physical origin (appendix~\ref{app:removal}).

The cosmological parameters are much less affected by $t_\times$. Marginalising this component in the neural likelihood shifts the cosmological posterior means by at most $0.16\sigma$ in the joint analysis and $0.32\sigma$ in $TT$, while the uncertainties of several relative calibration parameters increase by about $40$--$50\%$. The cosmological posterior means of the joint analysis therefore remain stable against the dominant discrepancy identified by the PPCs.
\section{Conclusions}
\label{sec:discussion}

In this work, we have applied simulation-based inference to the high-$\ell$ temperature and polarisation spectra of the final Planck data release (PR4). Our approach combines map-level forward modelling, linear data compression and neural likelihood estimation. By testing the method on simulated data and comparing our results with those obtained from Gaussian likelihoods, we have been able to assess the information retained by the compression, investigate the statistical properties learned by the NLE, and test how well our forward model describes the Planck data. Our main conclusions are as follows.

The main purpose of this work is to demonstrate the effectiveness of using SBI for CMB analysis, choosing as a test-bed high-$\ell$ Planck data, where we expect a Gaussian likelihood to be a good approximation.  We apply MOPED compression to pseudo-C$_\ell$ power spectra, which should be very close to information-preserving, augmented by a few additional summaries to increase the information content, ultimately reducing $3\times 10^4$ data points to 32 compressed summaries.  We use NLE to learn the likelihood function, with an autoregressive flow as surrogate likelihood.  To estimate the accuracy of the posteriors, we have tested the NLE on simulated data with an exact Gaussian sampling distribution and find that the posterior means agree with those obtained from the exact likelihood to within $0.16 \sigma$.

For the Planck data, we find that a Gaussian likelihood function is a good approximation, albeit with a different covariance matrix from what is used in the HiLLiPoP analysis of Planck PR4 data. We obtain cosmological constraints from $TT$, $TE$, $EE$ and their joint combination, finding similar precision to HiLLiPoP but some shifts in parameter inference, which we trace to a difference between the effective covariance of our neural likelihood and the data-driven covariance used by HiLLiPoP.  Using a theoretical covariance matrix consistent with the Planck best-fit parameters makes HiLLiPoP agree closely with SBI. The neural likelihood obtained with SBI, however, does not require a separate step to determine the appropriate covariance matrix. Rather, the full likelihood shape is determined directly from the forward model simulations.

Our posterior predictive checks identify a combination of temperature cross-spectra that is poorly described by both our forward model and the HiLLiPoP model. This combination is primarily sensitive to foregrounds and relative calibration, and its exclusion has little effect on the marginal constraints on individual cosmological parameters.

One of the advantages of working with the high-$\ell$ Planck data is that we have been able to assess the different stages of an SBI analysis separately. Data compression is often a practical necessity in cosmological applications of SBI, but the choice of a theoretically well-motivated compression scheme does not by itself ensure that sufficient information is retained. It is therefore important to explicitly quantify the information loss introduced by compression before proceeding with SBI. In our case, the first-order score evaluated at the fiducial point retains nearly all the cosmological information, but loses a significant amount of information on some of the calibration parameters. Quantifying this loss allows us not only to assess the quality of the compression but also to identify where and how it needs to be improved.

A similar consideration applies to the assessment of the NLE. Close agreement between parameter posteriors can conceal differences between the underlying likelihoods. Conversely, a disagreement may reflect limitations of the Gaussian likelihood rather than a failure of the NLE. Where an analytic or semi-analytic likelihood is available, much more can be learnt by examining the geometry of the likelihood in the multidimensional summary space. Independent simulations allow us to assess the accuracy of both likelihoods without assuming that either is exact. In our analysis, this reveals statistical properties of the forward model that are better described by the NLE, despite their relatively small impact on the parameter posteriors.

These considerations become particularly important when moving from simulated to real data. It is possible to obtain seemingly reasonable cosmological constraints without establishing that either the compression or the density estimation is sufficiently accurate. Unless these sources of error have been assessed, it is difficult to interpret differences between SBI and conventional likelihood-based analyses. Our primary aim in this work has been to develop and validate an SBI framework for CMB parameter inference. To this end, we have chosen to infer all 23 cosmological, foreground and calibration parameters jointly in the $TTTEEE$ analysis, essentially because the SBI can deal successfully with this number of parameters. For future experiments where the number of nuisance parameters may be too large for SBI to infer them all, we can include them in the simulator but not attempt to infer them.  This is equivalent to marginalising over their posterior distribution (see, e.g., \cite{Williamsonetal2026}). 

There are, nevertheless, several aspects of our forward model that could be improved. Foreground emission, in particular, remains one of the most challenging components to model. In this work, we have relied on power-spectrum templates to describe the foregrounds, rather than modelling their more complex spatial and frequency-dependent properties. Our noise model also neglects correlations between pixels, and we do not explicitly simulate the full data processing from time-ordered observations to maps. More realistic simulations would allow us to propagate the uncertainties associated with these effects to the inferred parameters, without having to derive their contributions to the likelihood analytically.

The high-$\ell$ Planck analysis presented here serves as a benchmark for the development and validation of SBI methods for the CMB. An important next step is to extend this approach to observations from Stage-IV CMB surveys, where the increased sensitivity will place greater demands on the modelling of foregrounds, instrumental noise and other systematic effects. Of particular interest is the inference of primordial $B$-modes at low multipoles, where foreground contamination is substantial and the Gaussian approximation to the power-spectrum likelihood is less well motivated. The flexibility of SBI also allows us to extract information directly from the maps beyond the two-point statistics considered in this work. For example, in the context of delensing, we could investigate whether additional four-point statistics improve constraints on the tensor-to-scalar ratio $r$ beyond those obtained using lensing templates. The framework developed and validated in this work provides a foundation for extending SBI to a wider range of cosmological analyses with the next generation of CMB experiments.

\acknowledgments

Xing Li acknowledges support from the UK Science and Technology Facilities Council (STFC) through a Doctoral Training Partnership studentship at Imperial College London. We acknowledge computational resources and support provided by the Imperial College Research Computing Service (\href{https://doi.org/10.14469/hpc/2232}{doi:10.14469/hpc/2232}). This work makes use of publicly available data products from the Planck Collaboration. We used Codex (OpenAI) to assist with editing parts of the manuscript and developing parts of the analysis code. We reviewed and revised the text and manually checked the AI-assisted code.

\section*{Code Availability Statement}
The analysis code used in this work will be publicly available at \url{https://github.com/XingLi2000/planck-pr4-sbi}.

\appendix
\providecommand{\Cfm}{\mathbf C_{\rm fm}}
\providecommand{\Ct}{\mathbf C_{t}}

\section{Numerical details of the forward model}
\label{app:numerics}

Writing $D_\ell=\ell(\ell+1)C_\ell/(2\pi)$, the individual foreground contributions are
\begin{align}
D_\ell^{{\rm dust},XY}(\nu,\nu')
&= A_{\rm dust}^{X}A_{\rm dust}^{Y}
r_{\nu,{\rm dust}}^{X}r_{\nu',{\rm dust}}^{Y}
\mathcal D_\ell^{{\rm dust},XY}(\nu,\nu'),\\
D_\ell^j(\nu,\nu')
&= A_j r_{\nu,j}r_{\nu',j}\mathcal D_\ell^j,\\
D_\ell^{\rm tSZ\times CIB}(\nu,\nu')
&= -\xi\sqrt{A_{\rm tSZ}A_{\rm CIB}}
\left(r_{\nu,{\rm tSZ}}r_{\nu',{\rm CIB}}
+r_{\nu,{\rm CIB}}r_{\nu',{\rm tSZ}}\right)
\mathcal D_\ell^{\rm tSZ\times CIB},
\end{align}
where $j\in\{{\rm CIB,tSZ,kSZ,radio,IR}\}$, $\mathcal D_\ell$ denotes the corresponding HiLLiPoP spectral template and $r_{\nu,j}$ the frequency scaling in thermodynamic temperature units. For Galactic dust, the $E$-mode scaling uses the polarisation parameters $A_{\rm dust}^{P}$ and $\beta_{\rm dust}^{P}$. The non-Galactic foreground templates are normalised at $\ell=3000$, with the radio and infrared point-source templates proportional to $\ell(\ell+1)$.

The frequency scaling is given by
\begin{equation}
r_{\nu,j}=\frac{f_j(\nu_j^{\rm eff}(\nu))}{f_j(\nu_{0,j})},
\end{equation}
where $\nu_j^{\rm eff}(\nu)$ is the effective frequency of channel $\nu$ for component $j$ and $\nu_{0,j}$ is the reference frequency. The functions $f_j$ are
\begin{equation}
f_j(\nu)=
\begin{cases}
\nu^{\beta_j}B_\nu(T_j)/G_\nu,
& j\in\{{\rm dust,CIB,IR}\},\\
\nu^{\beta_{\rm radio}}/G_\nu,
& j={\rm radio},\\
x\coth(x/2)-4,
& j={\rm tSZ},\\
1,
& j={\rm kSZ}.
\end{cases}
\end{equation}
Here $B_\nu(T)$ is the Planck function, $G_\nu=\left.\partial B_\nu(T)/\partial T\right|_{T=T_{\rm CMB}}$ and $x=h_{\rm P}\nu/(k_{\rm B}T_{\rm CMB})$. Following HiLLiPoP, we adopt $T_{\rm dust}=19.6\,{\rm K}$, $T_{\rm CIB}=T_{\rm IR}=25\,{\rm K}$, $\beta_{\rm IR}=\beta_{\rm CIB}$ and $\beta_{\rm radio}=-0.8$. The reference frequency is 143\,GHz, except for Galactic dust, which is referenced to the effective frequency of the 353\,GHz channel.

The dust spectra at different frequencies enter the map simulations through the joint covariance of the temperature and polarisation fields. Sampling a Gaussian field requires a positive-semidefinite covariance at every multipole. The HiLLiPoP dust model specifies the spectrum of each frequency pair separately, and the resulting $6\times6$ matrix $\mathbf F_\ell^{\rm dust}$ of equation~\eqref{eq:forward-dust-cov} can have small negative eigenvalues. We first set the negative eigenvalues of the temperature and polarisation blocks $\mathbf F_\ell^{TT}$ and $\mathbf F_\ell^{EE}$ to zero. We then clip the singular values of $\mathbf K_\ell=(\mathbf F_\ell^{TT})^{-1/2}\mathbf F_\ell^{TE}(\mathbf F_\ell^{EE})^{-1/2}$ at $1-10^{-12}$ and reconstruct the cross-block. We take the inverse square roots on the non-zero eigenspaces of the two blocks and set the cross-block to zero outside them. The full matrix is then positive semidefinite, since no singular value of $\mathbf K_\ell$ exceeds one.

The simulations and the covariance $\Cfm$ use the regularised dust spectra, while the mean of the Gaussian reference uses the original HiLLiPoP spectra. At the fiducial point the resulting shift in the mean of the compressed data has norm $0.084$ ($TT$), $0.016$ ($TE$), $0.003$ ($EE$) and $0.081$ ($TTTEEE$), in units of the scatter of a single realisation. Its size and direction are stable at the two other parameter points tested. Along the leading $TT$ direction of section~\ref{sec:likelihood-interpretation}, regularisation changes the predicted variance by less than $0.05\%$.

The local noise covariance $\boldsymbol\Sigma_{a,p}$ of section~\ref{sec:forward-model} is also not positive semidefinite in a small number of pixels. We impose a small positive floor on the variances, limit the correlation coefficients to $\pm0.999$ and factorise the $3\times3$ matrix. If a pivot vanishes, we draw that component independently with its own variance. This correction introduces no correlations between pixels or detector sets.

The compression in section~\ref{sec:completion} requires derivatives of the mean spectra with respect to the calibration parameters. For a pair of distinct detector sets, calibration multiplies the corrected cross-spectrum by $g_a^Xg_b^Y$, as in equation~\eqref{eq:spectrum-calibration}. If $\psi$ changes the uncalibrated spectrum but not the detector gains, differentiation gives
\begin{align}
  \frac{\partial\widetilde C_{\ell,\rm cal}^{X_aY_b}}
       {\partial c_a}
    &=\frac{1}{c_a}\widetilde C_{\ell,\rm cal}^{X_aY_b},
    \label{eq:calibration-cross-derivative}\\
  \frac{\partial^2\widetilde C_{\ell,\rm cal}^{X_aY_b}}
       {\partial\psi\,\partial c_a}
    &=\frac{g_a^Xg_b^Y}{c_a}
      \frac{\partial\widetilde C_{\ell}^{X_aY_b}}{\partial\psi}.
\end{align}
Likewise, since both detector gains contain $A_{\rm Planck}^{-1}$,
\begin{align}
  \frac{\partial\widetilde C_{\ell,\rm cal}^{X_aY_b}}
       {\partial A_{\rm Planck}}
  &=-\frac{2}{A_{\rm Planck}}
      \widetilde C_{\ell,\rm cal}^{X_aY_b},
      \label{eq:absolute-calibration-cross-derivative}\\
  \frac{\partial^2\widetilde C_{\ell,\rm cal}^{X_aY_b}}
       {\partial\psi\,\partial A_{\rm Planck}}
  &=-\frac{2g_a^Xg_b^Y}{A_{\rm Planck}}
      \frac{\partial\widetilde C_{\ell}^{X_aY_b}}{\partial\psi}.
\end{align}
Since the coaddition weights are fixed, the mixed derivatives also contribute to the coadded mean spectra. They account for the change in the calibration response away from $\theta_*$ discussed in section~\ref{sec:completion}.

\section{Compression: construction and tests}
\label{app:extra-results}

The four variants of the compression in table~\ref{tab:compression-summary} differ in how we evaluate the response $\mathbf D_m$ at the construction points and how we choose each additional direction. The Hessian construction uses the local expansion of equation~\eqref{eq:hessian-response-expansion}, while the Regional construction evaluates the response directly at each point. The determinant rule (D) maximises the mean gain in $\tfrac12\ln\det\boldsymbol\Lambda_k$ (equation~\eqref{eq:completion-direction}). The eigenvalue rule (E) targets the smallest retained fraction of the precision, $\rho_{\min}$. These rules adapt the D- and E-optimality criteria of experimental design \cite{Kiefer1959}. We use Hessian-D throughout the main analysis.

We use separately scrambled Sobol sequences transformed through the parameter priors for construction (256 points), validation (eight sets of 32 points) and testing (eight sets of 64 points). For the determinant rule we maximise equation~\eqref{eq:completion-direction} by conjugate-gradient steps on the unit sphere orthogonal to the retained subspace. We start from up to five leading eigenvectors of the average residual response and keep the best converged solution. We evaluate the Jacobians directly at all validation and test points.

For each sequence of directions we choose the smallest $k$ that meets three conditions on the validation set. The first is the precision threshold of equation~\eqref{eq:retention-threshold}. The other two measure how much information further directions would add. We define
\begin{align}
    \overline U_k
        &=\left\langle \frac12\ln\det\boldsymbol\Lambda_k\right\rangle_{\rm val},
        \label{eq:completion-utility}\\
    \Delta I_k
        &=\overline U_{k+1}-\overline U_k,
        \label{eq:completion-gain}
\end{align}
and require
\begin{align}
    \Delta I_{k+j}
        &<-\ln(0.99),\qquad j=0,1,2,
        \label{eq:completion-selection}\\
    \overline U_k
        &\geq \overline U_{k_{\rm best}}
        -\operatorname{SE}(\overline U_{k_{\rm best}}),
        \label{eq:completion-one-se}
\end{align}
where $k_{\rm best}$ maximises $\overline U_k$ and the standard error is computed from the eight validation sets. Thus each of the next three gains must be small and the mean log determinant must lie within one standard error of its maximum. For example, in $TE$ the baseline score needs only four additional directions to meet the precision threshold, but ten to meet the last condition. In $EE$ the baseline score already meets the threshold, but six additional directions are needed to meet the last condition (figure~\ref{fig:retention}).

All 16 completed summaries meet the precision threshold on the independent test set. For each generalised eigenvector $\mathbf v$ of section~\ref{sec:completion}, the regularised Fisher variance increases by a factor $1/\rho$ for the combination $\mathbf w^{\mathsf T}\boldsymbol\vartheta$ with $\mathbf w=\boldsymbol\Lambda_{\rm full}\mathbf v$. For any linear combination the factor lies between $1$ and $1/\rho_{\min}$. Table~\ref{tab:compression-summary} also gives the mean loss over the test points,
\begin{equation}
    \overline{\mathcal L}_k
      =\left\langle\frac12\left[
        \ln\det\boldsymbol\Lambda_{\rm full}
        -\ln\det\boldsymbol\Lambda_k\right]
        \right\rangle,
    \label{eq:compression-logdet-loss}
\end{equation}
in nats. Both tests use the regularised Fisher matrices. We assess the effect on the posterior separately.

\begin{table}[tbp]
\centering\small
\setlength{\tabcolsep}{6pt}
\begin{tabular}{@{}lrrrr@{}}
\hline
Summary & Dimension & $Q_{0.01}(\rho_{\min})$ & Mean loss [nat] & $D_{\rm sym}^{G}$ [nat]\\
\hline

\multicolumn{5}{@{}l}{\rule{0pt}{2.3ex}$TT$: $N_d=10\,646$, baseline rank $21$}\\
Baseline score & 21 & 0.4067 & 0.3117 & 0.2794 \\
Hessian-E & 31 & 0.9716 & 0.0071 & 0.004829 \\
\textbf{Hessian-D} & 29 & 0.9624 & 0.0101 & 0.004461 \\
Regional-E & 29 & 0.9720 & 0.0068 & 0.003671 \\
Regional-D & 27 & 0.9614 & 0.0100 & 0.005667 \\
\hline
\multicolumn{5}{@{}l}{\rule{0pt}{2.3ex}$TE$: $N_d=9\,816$, baseline rank $15$}\\
Baseline score & 15 & 0.7877 & 0.0482 & 0.03218 \\
Hessian-E & 26 & 0.9950 & 0.0016 & 0.001468 \\
\textbf{Hessian-D} & 25 & 0.9944 & 0.0017 & 0.001503 \\
Regional-E & 24 & 0.9945 & 0.0017 & 0.001738 \\
Regional-D & 24 & 0.9935 & 0.0015 & 0.002203 \\
\hline
\multicolumn{5}{@{}l}{\rule{0pt}{2.3ex}$EE$: $N_d=9\,296$, baseline rank $14$}\\
Baseline score & 14 & 0.9705 & 0.0068 & 0.002365 \\
Hessian-E & 23 & 0.9981 & 0.0008 & 0.001763 \\
\textbf{Hessian-D} & 20 & 0.9894 & 0.0028 & 0.001832 \\
Regional-E & 19 & 0.9976 & 0.0010 & 0.001569 \\
Regional-D & 16 & 0.9894 & 0.0028 & 0.002101 \\
\hline
\multicolumn{5}{@{}l}{\rule{0pt}{2.3ex}$TTTEEE$: $N_d=29\,758$, baseline rank $23$}\\
Baseline score & 23 & 0.3627 & 0.3226 & 0.1711 \\
Hessian-E & 32 & 0.9679 & 0.0101 & 0.01088 \\
\textbf{Hessian-D} & 32 & 0.9770 & 0.0090 & 0.009944 \\
Regional-E & 30 & 0.9744 & 0.0095 & 0.00961 \\
Regional-D & 29 & 0.9769 & 0.0090 & 0.009053 \\
\hline
\end{tabular}
\caption{Dimensions and tests of the baseline score and the four completed summaries. The first percentile of $\rho_{\min}$ and the mean loss of equation~\eqref{eq:compression-logdet-loss} are evaluated at 512 independent test points. The required first percentile is $(1.02)^{-2}\simeq0.961$. The last column compares posterior means and covariances with those from the full spectra for the simulated observation of section~\ref{sec:compression-validation} (equation~\eqref{eq:dsym-gaussian}). We use Hessian-D (bold) in the main analysis.}
\label{tab:compression-summary}
\end{table}

We compare the marginal widths and joint constraints from each summary with those from the full spectra. For the simulated observation of figure~\ref{fig:compression-mean-shifts}, the largest relative change in any marginal posterior standard deviation is $1.49\%$ across the four completed summaries and $1.13\%$ for Hessian-D. We summarise the joint agreement by the symmetrised Kullback--Leibler divergence between Gaussians fitted to the posterior means and covariances of all inferred parameters,
\begin{equation}
 D_{\rm sym}^{G}=\tfrac12\left[
   D_{\rm KL}(G_{1}\Vert G_{2})+D_{\rm KL}(G_{2}\Vert G_{1})\right].
 \label{eq:dsym-gaussian}
\end{equation}
The compressed Gaussian analyses use the same simulated observation, prior and spectral model as the full-spectral reference. For each summary we transform the data, predicted mean and covariance with the same fixed linear operator.

\begin{figure}[tbp]
    \centering
    \includegraphics[width=0.6\linewidth]{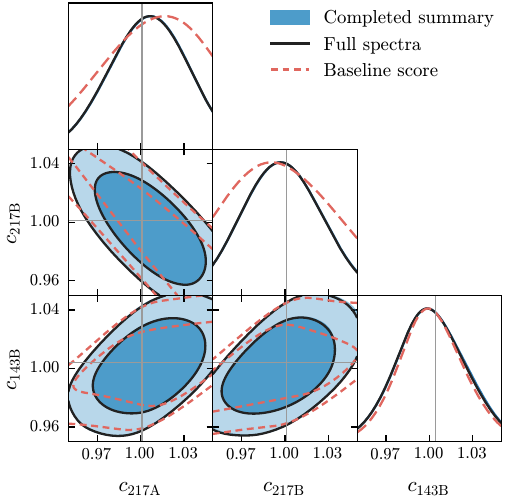}
    \caption{Joint and marginal posteriors of three relative calibration parameters for the same simulated $TE$ observation. We use the Gaussian likelihood with the full spectra (black), the baseline score (red dashed) and the completed summary (blue), marginalising over all other parameters.}
\label{fig:te-compression-posteriors}
\end{figure}

In $TE$, the marginal posterior of $c_{143{\rm B}}$ changes very little, yet the baseline score alters its correlations with $c_{217{\rm A}}$ and $c_{217{\rm B}}$. The completed summary recovers the joint contours obtained from the full spectra (figure~\ref{fig:te-compression-posteriors}).

\section{Network training and posterior sampling}
\label{app:training}

We minimise the mean conditional negative log-likelihood with Adam, using batches of 1,024, zero weight decay and a gradient-norm limit of 5. After ten warm-up epochs the learning rate reaches $1.25\times10^{-4}$. We then use nine constant learning rates, decreasing by a factor of $0.4$ through the eighth and ending at $10^{-7}$. We change the rate after 100 epochs without improvement in the validation loss, with a limit of 1,000 epochs at each of the first eight rates. At each change we restore the best network and the corresponding optimiser state. We retain the network with the lowest validation loss over the whole run.

The weights of equation~\eqref{eq:neural-ensemble-weights} are close to $0.1$ for all ten networks. For the simulated $EE$ observation, giving the networks equal weights shifts the posterior means by at most $0.032\sigma$ over all 14 parameters. For the six cosmological parameters, the largest shift is $0.027\sigma$ and the largest change in marginal width is $1.3\%$.

We sample the NLE posterior in the standard-normal coordinates of equation~\eqref{eq:parameter_gaussianization} with the No-U-Turn sampler in Pyro \cite{Bingham2019}. We use four independent chains, a diagonal mass matrix and a target acceptance of $0.8$. For the comparison in section~\ref{sec:controlled-likelihoods}, each chain has 2,000 warm-up steps and at least 5,000 retained samples. For the coverage tests in section~\ref{sec:validation} we start with 800 warm-up steps and 2,000 retained samples per chain.

For the 800 posteriors in the coverage tests, we require a rank-normalised $\widehat R\leq1.01$ for every parameter and principal component, bulk and tail effective sample sizes of at least 400 for each cosmological parameter, and no divergent transitions. The means and standard deviations from the two halves of each chain must agree to within $0.1$ posterior standard deviations.

All $TE$ and $EE$ posteriors met these criteria. For 20 of the 200 $TT$ and 58 of the 200 $TTTEEE$ posteriors we extended the chains or used a tempered Hamiltonian sampler. We run four independent ladders of 22 replicas with densities $\pi_\beta(\mathbf u)\propto\widehat L(\mathbf t\mid\mathbf u)^\beta\phi(\mathbf u)$, where $\phi$ is the standard-normal prior and $\beta$ runs from 1 to 0. Neighbouring replicas exchange states with the Metropolis probability. We retain only the $\beta=1$ samples and apply the same convergence tests.

After further sampling, warnings about the numerical accuracy of the tails remain for 2 $TT$ and 9 $TTTEEE$ posteriors. For 6 and 16 posteriors, respectively, some uncertainty remains about how fully the chains explored the posterior. We include all 800 posteriors in the coverage tests.

\section{Posterior coverage tests}
\label{app:calibration}

We use the pulls of equation~\eqref{eq:pull} to check the posterior means and widths for the 200 simulated observations of section~\ref{sec:validation}. At fixed $\mathbf t$, the input parameters follow the true posterior. If the inferred posterior is exact, $\langle z_i\mid\mathbf t\rangle=0$ and $\langle z_i^2\mid\mathbf t\rangle=1$, irrespective of the posterior shape. These moments are unchanged on averaging over $\mathbf t$. Of the 148 means and standard deviations in table~\ref{tab:pulls}, six differ from their expected values by more than two standard errors, compared with about seven expected by chance. The largest departure occurs in $EE$, where the standard deviation of the pulls for $c_{100{\rm B}}$ is $0.91$, or $2.5$ standard errors below unity.

\begin{table}[tbp]
\centering
\footnotesize
\setlength{\tabcolsep}{5pt}
\renewcommand{\arraystretch}{1.08}
\begin{tabular}{@{}lcccccccc@{}}
\hline
 & \multicolumn{2}{c}{$TT$} & \multicolumn{2}{c}{$TE$} & \multicolumn{2}{c}{$EE$} & \multicolumn{2}{c}{$TTTEEE$}\\
Parameter & mean & s.d. & mean & s.d. & mean & s.d. & mean & s.d.\\
\hline
\multicolumn{9}{@{}l}{\rule{0pt}{2.2ex}\emph{Cosmology}}\\
$\omega_{\rm b}$ & $-0.02$ & $1.01$ & $+0.04$ & $1.05$ & $+0.01$ & $0.95$ & $+0.06$ & $1.07$\\
$\omega_{\rm c}$ & $+0.12$ & $0.97$ & $-0.01$ & $1.06$ & $+0.05$ & $1.06$ & $+0.06$ & $0.99$\\
$\theta_{\rm MC}$ & $+0.11$ & $1.06$ & $+0.00$ & $0.97$ & $+0.10$ & $1.00$ & $+0.06$ & $1.01$\\
$\ln(10^{10}A_{\rm s})$ & $+0.05$ & $0.99$ & $+0.00$ & $1.05$ & $+0.04$ & $1.04$ & $+0.04$ & $0.98$\\
$n_{\rm s}$ & $-0.12$ & $1.05$ & $-0.06$ & $0.97$ & $-0.05$ & $0.99$ & $-0.06$ & $1.08$\\
$\tau$ & $+0.00$ & $1.03$ & $+0.01$ & $0.98$ & $-0.01$ & $0.99$ & $+0.01$ & $1.03$\\
\multicolumn{9}{@{}l}{\rule{0pt}{2.2ex}\emph{Foregrounds}}\\
$A_{\rm dust}^{T}$ & $-0.08$ & $0.90$ & $+0.01$ & $1.07$ & -- & -- & $-0.05$ & $0.90$\\
$\beta_{\rm dust}^{T}$ & $-0.04$ & $0.94$ & $-0.05$ & $0.93$ & -- & -- & $-0.04$ & $0.93$\\
$A_{\rm dust}^{P}$ & -- & -- & $+0.07$ & $0.98$ & $-0.00$ & $0.94$ & $+0.03$ & $0.92$\\
$\beta_{\rm dust}^{P}$ & -- & -- & $-0.08$ & $0.95$ & $-0.07$ & $0.96$ & $-0.07$ & $0.95$\\
$A_{\rm CIB}$ & $+0.11$ & $0.98$ & -- & -- & -- & -- & $+0.10$ & $1.00$\\
$\beta_{\rm CIB}$ & $-0.01$ & $0.94$ & -- & -- & -- & -- & $+0.00$ & $0.94$\\
$A_{\rm tSZ}$ & $+0.08$ & $1.02$ & -- & -- & -- & -- & $+0.09$ & $1.02$\\
$A_{\rm kSZ}$ & $-0.03$ & $1.02$ & -- & -- & -- & -- & $-0.04$ & $1.00$\\
$\xi$ & $-0.13$ & $1.03$ & -- & -- & -- & -- & $-0.12$ & $1.05$\\
$A_{\rm radio}$ & $+0.04$ & $1.03$ & -- & -- & -- & -- & $+0.03$ & $1.05$\\
$A_{\rm IR}$ & $+0.01$ & $0.95$ & -- & -- & -- & -- & $+0.00$ & $0.95$\\
\multicolumn{9}{@{}l}{\rule{0pt}{2.2ex}\emph{Calibration}}\\
$A_{\rm Planck}$ & $-0.10$ & $1.01$ & $-0.10$ & $1.01$ & $-0.11$ & $1.01$ & $-0.09$ & $1.01$\\
$c_{100{\rm A}}$ & $-0.17$ & $1.13$ & $-0.03$ & $1.06$ & $-0.10$ & $1.04$ & $-0.13$ & $1.14$\\
$c_{100{\rm B}}$ & $+0.02$ & $0.94$ & $-0.07$ & $0.95$ & $+0.00$ & $0.91$ & $-0.02$ & $0.94$\\
$c_{143{\rm B}}$ & $-0.14$ & $0.99$ & $-0.05$ & $1.00$ & $-0.08$ & $0.96$ & $-0.15$ & $1.01$\\
$c_{217{\rm A}}$ & $-0.06$ & $0.93$ & $-0.02$ & $0.99$ & $-0.08$ & $0.94$ & $-0.08$ & $0.98$\\
$c_{217{\rm B}}$ & $-0.04$ & $1.01$ & $-0.00$ & $1.03$ & $+0.02$ & $1.06$ & $-0.02$ & $1.03$\\
\hline
\end{tabular}
\caption{Mean and standard deviation of the pulls for each parameter and data combination. The standard errors are $0.06$--$0.08$ for the means and $0.04$--$0.08$ for the standard deviations, the latter estimated from the fourth moments of the pulls.}
\label{tab:pulls}
\end{table}
For each parameter, we estimate marginal coverage from the posterior quantiles of the true values across simulations. The central $68\%$ credible intervals for the cosmological parameters contain the true values in $59$--$73\%$ of the simulations. Coverage is lowest for $n_{\rm s}$ in $TTTEEE$ ($59\%$) and $TT$ ($60\%$), which share the same temperature data. After applying the Holm correction to the 74 exact binomial tests separately at each level ($50$, $68$, $90$ and $95\%$), we find no significant departure from nominal coverage.

We test joint coverage with TARP \cite{Lemos2023}. For each sky, we draw 64 reference points from the prior and measure distances in units of each parameter's prior standard deviation. For a reference point $\theta_{\rm ref}$, $f$ is the fraction of posterior samples closer to $\theta_{\rm ref}$ than the true parameter vector is. The fraction of reference points with $f\leq\alpha$, averaged over skies, estimates the coverage at level $\alpha$. To check the dependence on the choice of reference points, we draw 32 points from a Gaussian with the mean and marginal widths estimated from two of the four chains. We evaluate $f$ on the other two chains and then exchange their roles.

The 64 values of $f$ for a given sky are correlated, so we resample whole skies to estimate the uncertainties. Splitting the chains in half changes the coverage by less than $0.2$ percentage points, well below the statistical uncertainty from 200 skies. The $1\sigma$ and $2\sigma$ bands in figure~\ref{fig:tarp} apply at each level separately. For the full posterior, the largest pointwise departure from nominal coverage ranges from $2.1$ to $2.2\sigma$ across the four data combinations. In all four cases, nominal coverage lies within the simultaneous $95\%$ band over the 21 levels tested.

\section{Likelihood comparisons on simulated observations}
\label{app:likelihood-supplement}

\begin{figure}[tbp]
\centering
\includegraphics[width=\linewidth]{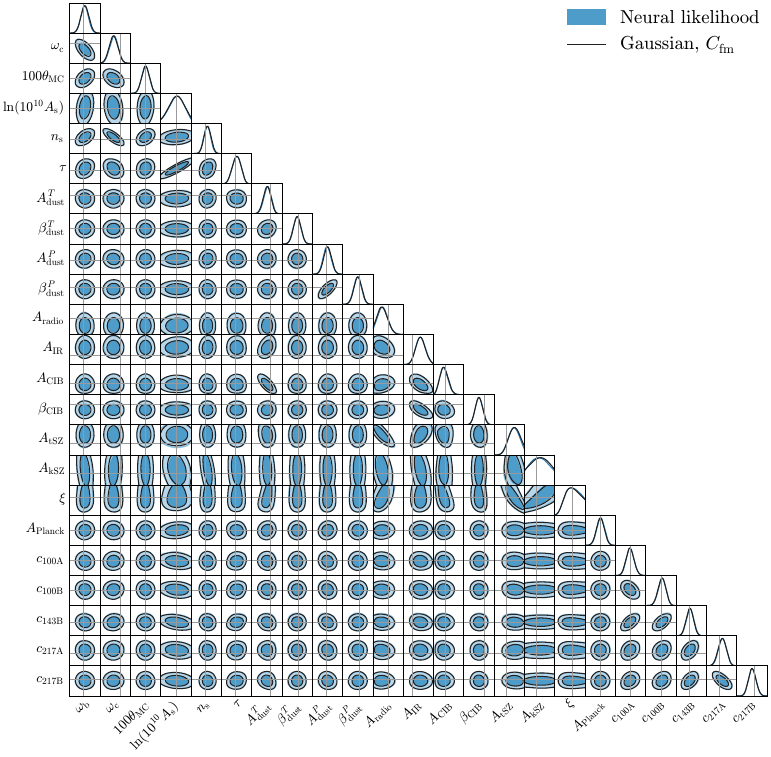}
\caption{As figure~\ref{fig:nle-posterior}, for all 23 cosmological, foreground and calibration parameters of the joint analysis.}
\label{fig:nle-calibration}
\end{figure}

The NLE posterior $P$ and the Gaussian reference posterior $G$ in figure~\ref{fig:nle-calibration} use the same prior and simulated observation (section~\ref{sec:controlled-likelihoods}). Their log-density ratio therefore differs from $\Delta\ln L(\theta)=\ln\widehat L(\mathbf t_{\rm obs}\mid\theta)-\ln L_G(\mathbf t_{\rm obs}\mid\theta)$ only by a constant, which cancels in the symmetrised Kullback--Leibler divergence,
\begin{equation}
 D_{\rm sym}=\tfrac12\left[D_{\rm KL}(P\Vert G)+D_{\rm KL}(G\Vert P)\right]
   =\tfrac12\left[\langle\Delta\ln L\rangle_P
                 -\langle\Delta\ln L\rangle_G\right],
 \label{eq:dsym-posterior}
\end{equation}
which we estimate by evaluating both likelihoods on samples from each posterior. No Gaussian approximation to the posteriors is involved. Table~\ref{tab:posterior-divergence} also includes the control ensemble of section~\ref{sec:exact-likelihood-control}.

\begin{table}[tbp]
\centering
\small
\begin{tabular}{@{}lrccc@{}}
\hline
Data comb. & $N_\theta$ & NLE vs.\ Gaussian & Control vs.\ Gaussian & NLE vs.\ control\\
\hline
$TT$     & 21 & $0.117\pm0.005$ & $0.091\pm0.004$ & $0.128\pm0.003$\\
$TE$     & 16 & $0.044\pm0.004$ & $0.036\pm0.004$ & $0.044\pm0.002$\\
$EE$     & 14 & $0.053\pm0.005$ & $0.041\pm0.005$ & $0.046\pm0.003$\\
$TTTEEE$ & 23 & $0.169\pm0.006$ & $0.188\pm0.005$ & $0.251\pm0.004$\\
\hline
\end{tabular}
\caption{Symmetrised Kullback--Leibler divergences between posteriors for the simulated observation of section~\ref{sec:controlled-likelihoods}, in nats (equation~\eqref{eq:dsym-posterior}). Uncertainties are Monte Carlo errors.}
\label{tab:posterior-divergence}
\end{table}

The shifts in figure~\ref{fig:nle-posterior} can be estimated to first order in $\Delta\ln L$ from samples of $G$ alone. Interpolating between $G$ and $P$ with $\Pi_\alpha\propto G\exp(\alpha\,\Delta\ln L)$ gives, for any function $f$,
\begin{equation}
 \frac{{\rm d}}{{\rm d}\alpha}\langle f\rangle_{\Pi_\alpha}
   ={\rm Cov}_{\Pi_\alpha}\!\left(f,\Delta\ln L\right).
 \label{eq:posterior-response}
\end{equation}
Across the four data combinations, the response at $\alpha=0$ reproduces the mean shifts to within an rms of $0.006$--$0.013\,\sigma_G$ and the ratios of standard deviations to within $0.006$--$0.009$.

To find the linear combination of parameters whose width changes most, we solve $\mathbf C_{\rm NLE}\mathbf v=\lambda\,\mathbf C_G\mathbf v$ for the two posterior covariances. The ratio of standard deviations $\sqrt\lambda$ differs most from unity in $EE$, where it is $1.103\pm0.007$ for a combination dominated by the polarised dust amplitude and the relative calibrations.

To test how well the likelihoods predict the scatter of the compressed spectra, we turn from a single simulated sky to an ensemble of skies at fixed parameters. We use half of the 1,000 simulations at the fiducial point to find the leading eigenvector $\mathbf u$ of the sample covariance of the whitened summary $\mathbf x$. In the other half we measure the variance of the projection $s=\mathbf u^{\mathsf T}\mathbf x$, with $\mathbf u$ normalised to unit length. Exchanging the halves gives a second estimate. Table~\ref{tab:variance-directions} compares both estimates with the variances along the same directions in 16,384 draws each from the NLE and the control ensemble.

\begin{table}[tbp]
\centering
\small
\begin{tabular}{@{}lcccc@{}}
\hline
Data comb. & Split & Forward model & NLE & Control\\
\hline
$TT$     & 1 & $1.88\pm0.11$ & $2.04\pm0.02$ & $0.98\pm0.01$\\
         & 2 & $1.97\pm0.14$ & $2.02\pm0.02$ & $0.98\pm0.01$\\
$TE$     & 1 & $1.56\pm0.11$ & $1.59\pm0.02$ & $0.94\pm0.01$\\
         & 2 & $1.58\pm0.11$ & $1.59\pm0.02$ & $0.96\pm0.01$\\
$EE$     & 1 & $1.17\pm0.08$ & $1.03\pm0.01$ & $1.00\pm0.01$\\
         & 2 & $1.10\pm0.07$ & $1.02\pm0.01$ & $1.02\pm0.01$\\
$TTTEEE$ & 1 & $1.52\pm0.10$ & $1.78\pm0.02$ & $0.98\pm0.01$\\
         & 2 & $1.63\pm0.11$ & $1.62\pm0.02$ & $0.98\pm0.01$\\
\hline
\end{tabular}
\caption{Variance along the leading direction in units of the variance of the Gaussian reference. The left panel of figure~\ref{fig:variance-direction} shows the average over the two splits.}
\label{tab:variance-directions}
\end{table}

Since $\Ct=\mathbf I$, the weights of the original spectra in $s$ are $\mathbf B^{\mathsf T}\mathbf u$. The leading $TTTEEE$ direction gives most weight to low-multipole $TE$ and $EE$, and its amplitude has a correlation of $0.7$ with that of the leading $TT$ direction. The weights locate the excess in the spectra but cannot separate the contributions of CMB, foregrounds and noise.

Along the $TT$ and $TTTEEE$ directions the absolute skewness of $s$ is at most $0.19$ and the excess kurtosis at most $0.43$. In $TE$ the skewness is $0.09$ and $-0.08$ in the two splits and the excess kurtosis is $0.49$ in both. This hints at slightly heavier tails in $TE$, but neither split establishes a departure from Gaussianity.

The mean log-likelihood gain of equation~\eqref{eq:predictive-score} allows us to compare the NLE with a Gaussian likelihood corrected along the leading direction alone. To isolate the effect of the excess variance, we change the variance of $s$ in the Gaussian reference from unity to its value $\lambda$ in the simulations. For $\langle s\rangle_{\rm sim}=0$, the mean log-likelihood gain is
\begin{equation}
 \left\langle\ln\mathcal N(s;0,\lambda)-\ln\mathcal N(s;0,1)\right\rangle
   =\tfrac12\left(\lambda-1-\ln\lambda\right).
 \label{eq:rank-one-gain}
\end{equation}
This result requires only the second moment of $s$. In practice, we estimate the leading direction and its variance $\hat\lambda$ from one half of the simulations and evaluate the gain on the other,
\begin{equation}
 \widehat{\Delta S}=-\tfrac12\ln\hat\lambda
   +\tfrac12\left(1-\hat\lambda^{-1}\right)\overline{s^2}_{\rm test},
 \label{eq:rank-one-gain-crossfit}
\end{equation}
where $\overline{s^2}_{\rm test}$ is the mean square of the projections in the second half, retaining any offset in the mean. The estimated gain can be negative.

\begin{table}[tbp]
\centering
\small
\begin{tabular}{@{}lccc@{}}
\hline
 & \multicolumn{2}{c}{NLE, $\Delta S$ [nat]} & Variance-corrected\\
Data comb. & prior-drawn & fiducial point & Gaussian [nat]\\
\hline
$TT$     & $+0.126\pm0.034$ & $+0.111\pm0.030$ & $+0.135\pm0.034$\\
$TE$     & $+0.043\pm0.018$ & $+0.014\pm0.022$ & $+0.054\pm0.031$\\
$EE$     & $+0.025\pm0.014$ & $-0.019\pm0.008$ & $-0.011\pm0.016$\\
$TTTEEE$ & $+0.007\pm0.035$ & $-0.011\pm0.026$ & $+0.048\pm0.033$\\
\hline
\end{tabular}
\caption{Mean log-likelihood gain over the Gaussian reference (equation~\eqref{eq:predictive-score}) for 1,000 simulations drawn from the prior and 1,000 at the fiducial point. The last column gives the gain at the fiducial point from correcting the Gaussian variance along the leading direction alone.}
\label{tab:scores}
\end{table}

In $TT$ at the fiducial point, the variance correction and the NLE give similar gains (table~\ref{tab:scores}). The variance correction changes the marginalised Fisher errors on the cosmological parameters by at most $0.30\%$ in $TT$, $0.36\%$ in $TE$ and $0.75\%$ in $TTTEEE$. The largest change over all parameters is $1.11\%$ for $A_{\rm dust}^{T}$ in $TTTEEE$.

\section{Additional results for the Planck data}
\label{app:removal}

\subsection{Cosmological constraints and posterior predictive checks}
\label{app:planck-spectra}

\begin{figure}[tbp]
\centering
\includegraphics[width=\linewidth]{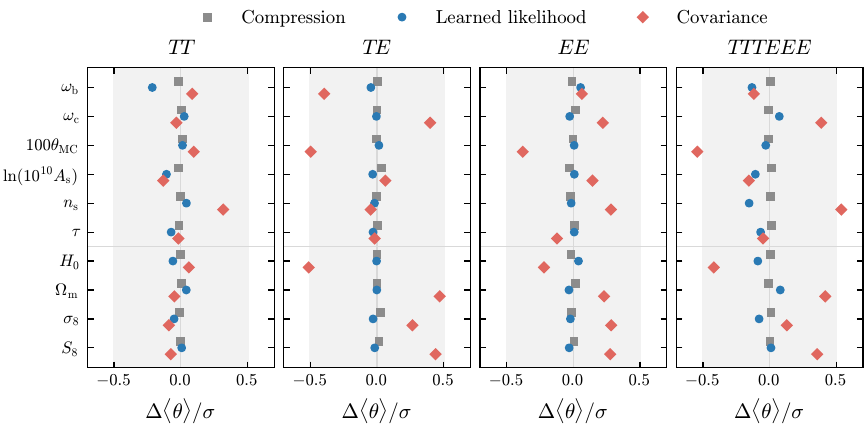}
\caption{Shifts in posterior means for Planck PR4 in units of the posterior standard deviation of the Gaussian reference with $\Cfm$ on the completed summary. Grey shows the effect of compression with $\Cfm$, blue the change from the Gaussian to the neural likelihood on the same summary, and red the change from $\Cfm$ to $\Chlp$ for the full spectra. The band marks $\pm0.5$.}
\label{fig:s7-grid}
\end{figure}

\begin{figure}[tbp]
\centering
\includegraphics[width=\linewidth]{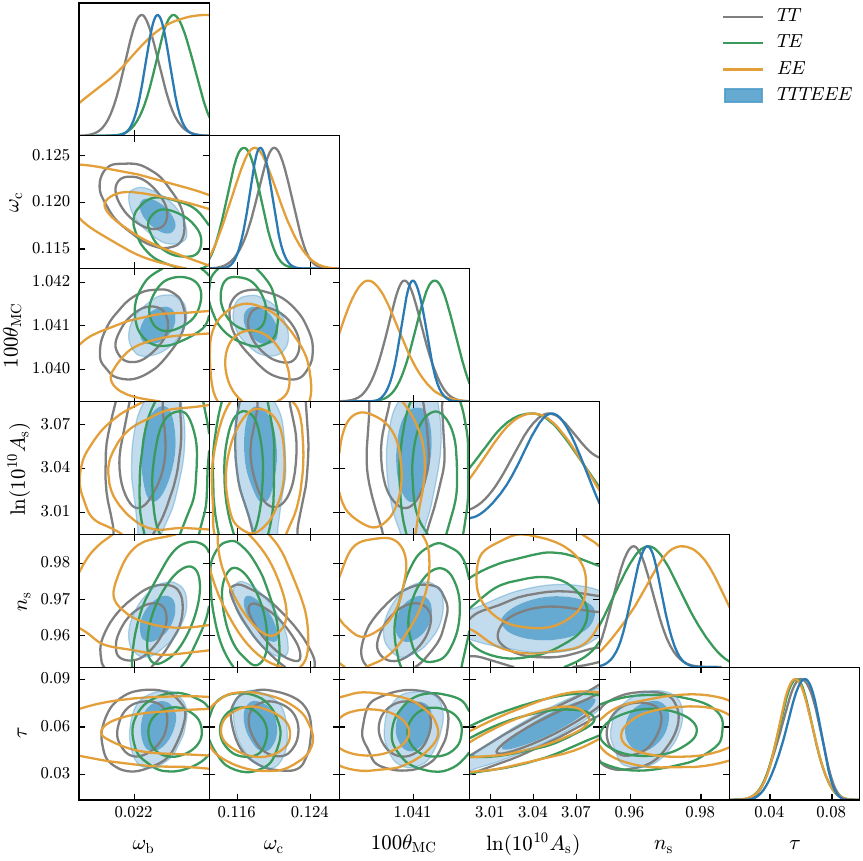}
\caption{Neural-likelihood constraints on the six cosmological parameters from Planck PR4 for $TT$ (grey), $TE$ (green), $EE$ (orange) and $TTTEEE$ (blue, filled). Contours enclose $68\%$ and $95\%$ of the posterior.}
\label{fig:s7-four}
\end{figure}

Figure~\ref{fig:s7-grid} shows the three contributions to the shifts in posterior means summarised in table~\ref{tab:s7-origin} for each cosmological and derived parameter. As a separate check, we applied the compression constructed with $\Cfm$ to a Gaussian analysis with $\Chlp$. The posterior means then shift by up to $0.55\sigma$ relative to the full spectra with the same $\Chlp$. A change of covariance therefore calls for a new test of the compression. Figure~\ref{fig:s7-four} compares the neural-likelihood constraints from the individual spectra with those from the joint analysis.

The posterior predictive checks of section~\ref{sec:realplanck-predictive} assess how well the fitted model reproduces the compressed Planck spectra. We pool the observed summary with the 500 posterior predictive simulations. For each of the 501 summaries we compute
\begin{equation}
 T=(\mathbf t-\bar{\mathbf t})^{\mathsf T}
   \widehat{\boldsymbol\Sigma}^{-1}(\mathbf t-\bar{\mathbf t}),
 \label{eq:ppc-distance}
\end{equation}
where $\bar{\mathbf t}$ and $\widehat{\boldsymbol\Sigma}$ are the mean and covariance of the other 500 summaries, with the covariance shrunk by $10\%$ towards its diagonal. We thus treat the observation and the simulations identically.

For Planck, omitting $t_\times$ reduces $T$ from $72.5$ to $24.2$ in $TT$ and from $67.5$ to $21.0$ in $TTTEEE$. Of the 500 simulations, 355 and 465 exceed the reduced values, respectively. Since we identified $t_\times$ using the same simulations, these counts describe the effect of omitting this component.

To test consistency between spectra we apply the same statistic to the difference between the two vectors of cosmological posterior means for each pair of spectra. Pooling Planck with the 200 simulated observations gives Planck ranks of $72$, $95$ and $66$ out of $201$ for $TT$--$TE$, $TT$--$EE$ and $TE$--$EE$, respectively.

\subsection{Evidence ratios}
\label{app:evidence}

For two likelihoods with the same prior, $Z_A/Z_B=\langle p_A(\mathbf t_{\rm obs}\mid\theta)/p_B(\mathbf t_{\rm obs}\mid\theta)\rangle_B$, where the average is over the posterior for $B$. For table~\ref{tab:s7-evidence} we combine two reference chains by bridge sampling. In $TT$ and $TTTEEE$ we use the full NLE posterior and the Gaussian reference posterior with $t_\times$ marginalised. In $TE$ and $EE$ both use the full summary.

We evaluate all likelihoods at the same parameter points, retaining their normalisations in the original summary coordinates. We use 2,048 points for $TT$, 1,792 for $TTTEEE$ and 1,536 each for $TE$ and $EE$. For the Gaussian likelihoods we marginalise over $t_\times$ by restricting the mean and covariance to the retained components. For the NLE we integrate over $t_\times$ by numerical quadrature at each point.

We estimate the Monte Carlo errors from 16 blocks of the chains. A second uncertainty comes from estimating $\boldsymbol\Sigma_*$ at $\theta_*$ with $327\,680$ draws from the NLE ($81\,920$ in $EE$). For the full summary, independent draws change the second row of table~\ref{tab:s7-evidence} by $-0.35\pm0.12$\,nat in $TT$ and $-0.17\pm0.20$\,nat in $TTTEEE$, with a compensating change in the third row. Neither error includes variation between independently trained ensembles.

Write the summary as $(\mathbf x,y)$ with $y=t_\times$. For likelihood $M$, the evidence ratio for $(\mathbf x,y)$ and $\mathbf x$ alone gives the predictive density of $y$ conditional on $\mathbf x$,
\begin{equation}
 \frac{Z_M^{\rm full}}{Z_M^{\rm marg}}
 =p_M(y_{\rm obs}\mid\mathbf x_{\rm obs})
 =\int p_M(y_{\rm obs}\mid\mathbf x_{\rm obs},\theta)\,
   p_M(\theta\mid\mathbf x_{\rm obs})\,{\rm d}\theta ,
 \label{eq:evidence-conditional}
\end{equation}
where $p_M(\theta\mid\mathbf x_{\rm obs})$ is the posterior from the retained components. Hence the ``full'' and ``marg.'' entries in table~\ref{tab:s7-evidence} differ by
\begin{equation}
 \ln\frac{Z_A^{\rm full}}{Z_B^{\rm full}}
 -\ln\frac{Z_A^{\rm marg}}{Z_B^{\rm marg}}
 =\ln\frac{p_A(y_{\rm obs}\mid\mathbf x_{\rm obs})}
          {p_B(y_{\rm obs}\mid\mathbf x_{\rm obs})} .
 \label{eq:evidence-difference}
\end{equation}

After marginalising over $t_\times$, we diagonalise the retained submatrix of $\boldsymbol\Sigma_*$ in coordinates where the Gaussian reference has unit covariance. Along its leading eigenvector the 1,000 simulations of section~\ref{sec:likelihood-interpretation} have variances of $2.0$ in $TT$ and $1.8$ in $TTTEEE$. The absolute cosines of the angles with the two directions of appendix~\ref{app:likelihood-supplement}, restricted to the same components, are $0.96$ and $0.95$ in $TT$ and $0.93$ and $0.83$ in $TTTEEE$.

At fixed parameters, increasing the variance along one eigenvector by a factor $\lambda$ changes the Gaussian log-likelihood by
\begin{equation}
 \Delta\ln L=-\frac{1}{2}\ln\lambda+\frac{1}{2}(1-\lambda^{-1})z^2,
 \label{eq:widening}
\end{equation}
where $z$ is the projection of $\mathbf t_{\rm obs}-\boldsymbol\mu_t(\theta)$ onto that eigenvector in units of the Gaussian reference standard deviation. At $\theta_*$ the leading eigenvector alone gives a gain of $2.1$\,nat in $TT$ ($\lambda=2.13$, $z=3.03$) and $1.3$\,nat in $TTTEEE$ ($\lambda=1.90$, $z=2.63$). The second row of table~\ref{tab:s7-evidence} includes all eigenvectors and averages the likelihood ratio over the Gaussian reference posterior before taking the logarithm.

\subsection{Impact and possible origin of the temperature contrast}
\label{app:impact}

We reweight the samples of appendix~\ref{app:evidence} to obtain the NLE posterior with $t_\times$ marginalised. In units of the standard deviation for the full summary, the largest cosmological mean shifts are $0.32\sigma$ for $\ln(10^{10}A_{\rm s})$ in $TT$ and $0.16\sigma$ for $n_{\rm s}$ in $TTTEEE$. The posterior standard deviations of $c_{143{\rm B}}$, $c_{217{\rm A}}$ and $c_{217{\rm B}}$ increase by $41$--$51\%$ in $TT$ and $38$--$45\%$ in $TTTEEE$. Monte Carlo errors are about $0.05\sigma$ on the shifts and $0.04$ on the width ratios.

Table~\ref{tab:removal} shows the corresponding changes for the Gaussian reference with $\Cfm$. The priors and the set of inferred parameters are unchanged. The foreground and calibration parameters omitted from the table shift by less than $0.3\sigma$ and change width by less than $12\%$.

\begin{table}[tbp]
\centering
\small
\renewcommand{\arraystretch}{1.08}
\begin{tabular}{@{}lcccc@{}}
\hline
 & \multicolumn{2}{c}{$TT$} & \multicolumn{2}{c}{$TTTEEE$}\\
Parameter & shift & s.d.\ ratio & shift & s.d.\ ratio\\
\hline
\multicolumn{5}{@{}l}{\rule{0pt}{2.2ex}\emph{Cosmology}}\\
$\omega_{\rm b}$ & $+0.10$ & $1.01$ & $-0.01$ & $1.00$\\
$\omega_{\rm c}$ & $-0.09$ & $1.00$ & $+0.00$ & $1.00$\\
$\theta_{\rm MC}$ & $+0.04$ & $1.01$ & $-0.01$ & $1.01$\\
$\ln(10^{10}A_{\rm s})$ & $+0.29$ & $0.95$ & $-0.00$ & $1.02$\\
$n_{\rm s}$ & $+0.12$ & $1.01$ & $-0.03$ & $0.99$\\
$\tau$ & $+0.22$ & $0.96$ & $-0.12$ & $1.02$\\
\multicolumn{5}{@{}l}{\rule{0pt}{2.2ex}\emph{Derived}}\\
$H_0$ & $+0.10$ & $1.01$ & $-0.01$ & $1.00$\\
$\Omega_{\rm m}$ & $-0.09$ & $1.00$ & $+0.00$ & $1.00$\\
$\sigma_8$ & $+0.20$ & $0.97$ & $-0.00$ & $1.01$\\
$S_8$ & $+0.03$ & $1.00$ & $+0.00$ & $0.99$\\
$\ln(10^{10}A_{\rm s})-2\tau$ & $+0.15$ & $1.25$ & $+0.27$ & $1.27$\\
\multicolumn{5}{@{}l}{\rule{0pt}{2.2ex}\emph{Foregrounds and calibration}}\\
$\beta_{\rm CIB}$ & $-1.01$ & $1.01$ & $-1.08$ & $1.00$\\
$A_{\rm IR}$ & $+0.66$ & $1.04$ & $+0.65$ & $1.04$\\
$\xi$ & $+0.15$ & $0.96$ & $+0.32$ & $0.92$\\
$c_{143{\rm B}}$ & $-0.22$ & $1.48$ & $-0.39$ & $1.46$\\
$c_{217{\rm A}}$ & $-0.10$ & $1.44$ & $-0.10$ & $1.44$\\
$c_{217{\rm B}}$ & $-0.05$ & $1.43$ & $-0.19$ & $1.45$\\
\hline
\end{tabular}
\caption{Effect of marginalising over $t_\times$ on the Gaussian reference posterior for Planck PR4 with the completed summary and $\Cfm$. Shifts are changes in posterior means in units of the standard deviation for the full summary. Ratios give the standard deviation after marginalisation divided by that for the full summary. Monte Carlo uncertainties are about $0.02$ on the shifts and $0.01$ on the ratios.}
\label{tab:removal}
\end{table}

Although the individual cosmological parameters have similar marginal widths in the two Gaussian analyses, the constraint on the amplitude $A_{\rm s}e^{-2\tau}$ weakens. The standard deviation of $\ln(10^{10}A_{\rm s})-2\tau$ increases by $25\%$ in $TT$ and $27\%$ in $TTTEEE$, consistent with the weaker calibration constraints. Over all linear combinations of the six cosmological parameters, the largest ratios of standard deviations are $1.32\pm0.01$ and $1.30\pm0.02$, respectively, using the generalised eigenvalue comparison of appendix~\ref{app:likelihood-supplement}.

The near cancellation of the CMB signal in $t_\times$ (section~\ref{sec:realplanck-predictive}) makes the contrast particularly sensitive to the frequency dependence of foreground emission. We tested how the temperature contrast changes when we vary the frequency scaling of Galactic dust or mask molecular clouds. In HiLLiPoP the dust template for each frequency pair is multiplied by $a(\nu_i)a(\nu_j)$, with $a=(1.92,3.91,13.24)$ at 100, 143 and 217\,GHz for $a(353\,{\rm GHz})=100$. Rescaling the coefficients by factors $g_i$ changes the residual by $-\sum_{ij}W_{ij}(g_ig_j-1)$, where $W_{ij}$ is the dust contribution to the contrast from each of the six frequency pairs. With all other parameters fixed, cancelling the $TT$ residual of $6.5$ requires raising the 100\,GHz coefficient by $60\%$ or lowering the 143\,GHz coefficient by $21\%$.

We tested three sets of empirical coefficients on the 1,646 binned HiLLiPoP $TT$ measurements. For each set we projected out the contrast, fitted 14 foreground and calibration parameters at fixed cosmology and predicted the contrast from the fit. For the first set we cross-correlated the CMB-subtracted Planck maps with the neutral-hydrogen map of \cite{HI4PI2016} within the HiLLiPoP masks at $\ell=500$--$850$. The coefficients agree with the model to within $7\%$ and leave a residual of about $6$.

Using the 545\,GHz map as a template at $\ell=500$--$1500$, we differenced a bright Galactic band and the cleanest sky to remove isotropic contributions. These coefficients and the map-based estimates of \cite{EfstathiouGratton2021} for mask60$-$mask25 and mask70$-$mask25 give residuals between $1.75$ and $4.51$. The spectrum-based coefficients of the same authors give residuals between $-0.99$ and $+1.09$ across all four masks. In these fits the radio point-source amplitude rises from $64$ to $76$, close to its prior bound of $78.5$, the Sunyaev--Zeldovich amplitudes decrease and the two 217\,GHz calibrations move further apart.

Finally, we masked the molecular clouds of \cite{DameThaddeus2022} and recomputed the cross-spectra from the detector-set maps, reducing the effective area by $1.5$--$3.3\%$ across frequency pairs. The observed contrast falls by $3.6$ standard deviations of the Gaussian reference, of which the model predicts $2.9$ from the dust removed with the clouds. The residual thus changes by $-0.7\pm0.7$. Two control masks of similar area in regions of weak CO emission change it by $+0.35$ and $+0.24$. These tests do not identify a unique origin for the contrast.

\clearpage
\bibliographystyle{JHEP}
\bibliography{biblio}

\end{document}